\pdfoutput=1
\PassOptionsToPackage{unicode}{hyperref}
\PassOptionsToPackage{hyphens}{url}
\PassOptionsToPackage{dvipsnames,svgnames,x11names}{xcolor}
\documentclass[
  11pt,
]{article}
\usepackage{amsmath,amssymb}
\usepackage[T1]{fontenc}
\usepackage[utf8]{inputenc}
\usepackage{textcomp} 
\usepackage{lmodern}
\DeclareUnicodeCharacter{2212}{\ensuremath{-}}
\DeclareUnicodeCharacter{2020}{\ensuremath{\dagger}}
\DeclareUnicodeCharacter{25AB}{\ensuremath{\square}}
\DeclareUnicodeCharacter{2191}{\ensuremath{\uparrow}}
\DeclareUnicodeCharacter{2193}{\ensuremath{\downarrow}}
\DeclareUnicodeCharacter{00D7}{\ensuremath{\times}}
\DeclareUnicodeCharacter{221E}{\ensuremath{\infty}}
\DeclareUnicodeCharacter{03BA}{\ensuremath{\kappa}}

\IfFileExists{upquote.sty}{\usepackage{upquote}}{}
\IfFileExists{microtype.sty}{
  \usepackage[]{microtype}
  \UseMicrotypeSet[protrusion]{basicmath} 
}{}
\makeatletter
\@ifundefined{KOMAClassName}{
  \IfFileExists{parskip.sty}{%
    \usepackage{parskip}
  }{
    \setlength{\parindent}{0pt}
    \setlength{\parskip}{6pt plus 2pt minus 1pt}}
}{
  \KOMAoptions{parskip=half}}
\makeatother
\usepackage{xcolor}
\usepackage{tikz}
\usetikzlibrary{arrows.meta,calc}
\usepackage[margin=1in]{geometry}
\usepackage{longtable,booktabs,array}
\usepackage{calc} 
\usepackage{etoolbox}
\makeatletter
\patchcmd\longtable{\par}{\if@noskipsec\mbox{}\fi\par}{}{}
\makeatother
\IfFileExists{footnotehyper.sty}{\usepackage{footnotehyper}}{\usepackage{footnote}}
\makesavenoteenv{longtable}
\usepackage{graphicx}
\makeatletter
\def\maxwidth{\ifdim\Gin@nat@width>\linewidth\linewidth\else\Gin@nat@width\fi}
\def\maxheight{\ifdim\Gin@nat@height>\textheight\textheight\else\Gin@nat@height\fi}
\makeatother
\setkeys{Gin}{width=\maxwidth,height=\maxheight,keepaspectratio}
\makeatletter
\def\fps@figure{htbp}
\makeatother
\usepackage{setspace}
\usepackage{caption}
\usepackage{etoolbox}
\AtBeginEnvironment{longtable}{\scriptsize}

\usepackage[hang,flushmargin]{footmisc}
\usepackage{xurl}
\usepackage{needspace}
\IfFileExists{bookmark.sty}{\usepackage{bookmark}}{\usepackage{hyperref}}
\IfFileExists{xurl.sty}{\usepackage{xurl}}{} 
\hypersetup{
  pdftitle={Generalized Difference-in-Differences: Honest DiD on Two Axes, and Its Regularization Counterpart},
  colorlinks=true,
  linkcolor={black},
  filecolor={Maroon},
  citecolor={black},
  urlcolor={blue},
  pdfcreator={LaTeX via pandoc}}

\title{Generalized Difference-in-Differences: Honest DiD on Two Axes, and Its Regularization Counterpart}
\author{Keunkwan
Ryu\thanks{Email: ryu@snu.ac.kr. The author thanks Kam-Hon Kan, Han Hong, Charles Horioka, and Jiyoung Park for helpful comments. All remaining errors are the author's. \raggedright Python and R code for the methods in this paper is available at \url{https://github.com/Keunkwan/GDD}, archived at \url{https://doi.org/10.5281/zenodo.24765218}. Python: \texttt{pip install \textquotedbl{}git+https://github.com/Keunkwan/GDD.git\#subdirectory=python\textquotedbl{}}. R: \texttt{remotes::install\_github(\textquotedbl{}Keunkwan/GDD\textquotedbl{}, subdir = \textquotedbl{}R/gdd\textquotedbl{})}.}\\[4pt]\normalsize Department
of Economics, Seoul National University}
\date{This version: December 2026 (v1.11)}

\begin{document}
\maketitle
\begin{abstract}
Difference-in-differences rests on parallel trends, which the data
cannot confirm. Honest DiD relaxes the assumption rather than imposing
it exactly: it allows parallel trends to fail by up to a bounded
multiple of the pre-treatment deviation the design displays, and reports
the largest multiple that can be allowed without overturning a
conclusion, its breakdown value. This paper develops Generalized
Difference-in-Differences (GDD), which poses the same question as a
regularization problem. The breakdown value, an identification concept,
turns out to be derivable from a seemingly unrelated regularization
problem, and the answer to that problem in turn takes the form of a
breakdown value. The breakdown value is a ratio of coefficients from the
long regression, in which all interactions enter together, the treatment
coefficient over the largest placebo coefficient, and it is exactly the
largest handicap the treatment coefficient can carry and still be the
last shrunk to zero under soft thresholding. Conversely, the critical
handicap of an asymmetrically penalized GDD regression, the GDD LASSO,
is exactly a ratio of the same form, built from short regressions that
each contain a single interaction. The two thus arrive at the same form,
yet they are never the same function of the cell means, because the long
regression measures each interaction net of the others and the short
regressions measure each on its own. GDD extends honesty from the time
axis to the group axis, opened by a second comparison group, and to both
at once, and shows that pooling either axis away tends to overstate
robustness. Both multipliers are point identified, and we report
one-sided lower confidence bounds for them.


\end{abstract}

\hypertarget{introduction}{%
\section{1. Introduction}\label{introduction}}

Difference-in-differences (DiD) belongs to a long tradition of comparing
changes in outcomes between treated and comparison groups, a tradition
that includes the longitudinal analysis of training programs by
Ashenfelter and Card (1985). Over the past three decades it has become
one of the standard research designs in applied economics, used to study
questions as varied as minimum wages (Card and Krueger, 1994) and racial
bias among sports referees (Price and Wolfers, 2010; Parsons et al.,
2011). Text mining of the profession's papers shows how central it has
become. Almost a quarter of NBER working papers in applied
microeconomics mention it (Currie, Kleven and Zwiers, 2020). Since 2002
its growth has been larger and more persistent than that of regression
discontinuity, while mentions of instrumental variables have stayed
roughly flat (Goldsmith-Pinkham, 2026). Among 684 articles in 25 leading
journals that use experiments or quasi-experiments, 241 use DiD, close
to the 281 that use instrumental variables (Brodeur, Cook and Heyes,
2020). Under no anticipation, meaning that the treated group's outcomes
before treatment are not affected by the treatment to come, and
(conditional) parallel trends in untreated potential outcomes, the
canonical DiD contrast identifies the average treatment effect on the
treated (ATT) (Abadie, 2005; Roth et al., 2023). The design is
attractive because its contrast is simple: it is computed from four cell
means, and the groups' paths before treatment can be plotted and
compared. What cannot be seen is the path that justifies the contrast.
After treatment, the treated group's untreated outcome is never
observed, and neither is the interaction the treated cell would have
shown without treatment, so parallel trends in the post-treatment period
can only be assumed.

That simplicity has a cost. The canonical two-group, two-period design
depends most heavily on parallel trends, an equality involving
unobservable counterfactual paths that no amount of data can confirm.
The recent literature on what else can go wrong, reviewed in Section
2.1, has not removed that dependence.

Honest DiD is the most direct response to that dependence. Building on
the partial-identification approach of Manski (2003) and the
bounded-variation assumptions of Manski and Pepper (2018),
Rambachan and Roth (2023) replace exact parallel trends with a
restriction that allows it to fail by a bounded amount, the bound being
a multiple of the pre-treatment deviation the design itself displays.
The treatment effect is then partially rather than point identified, and
the useful output is a breakdown value: the largest multiple of the
pre-treatment deviation under which a qualitative conclusion, such as
the sign of the treatment effect, still holds. The question shifts from
``Does parallel trends hold?'' to ``How far can it fail before the
conclusion changes?'', and the answer is honestly reported rather than
assumed away.

In the taxonomy of Roth et al.~(2023), GDD belongs to the work that asks
how far parallel trends may fail. Other methods in this group judge the
size of a possible failure by how far the groups drifted apart before
treatment. GDD judges it instead by placebo comparisons, in which no
group is treated. Unlike pre-treatment deviations, these placebos are not
shrunk by the way the estimate is computed.

\textbf{Setting and vocabulary.} We call a design \emph{m-by-n} when it
has \(m\) groups and \(n\) periods. Adding an earlier pre-treatment
period to the canonical 2-by-2 design gives the 2-by-3 design of Honest
DiD; adding instead a second untreated comparison group, the placebo
control group, gives the 3-by-2 design; adding both gives the 3-by-3
design, the benchmark design used throughout this paper. In the
saturated regression the interaction for the treated group after
treatment is the treatment interaction, the treatment effect plus any
failure of parallel trends, and the interactions of untreated cells are
placebo interactions, three in this paper's 3-by-3 design.

This paper develops Generalized Difference-in-Differences (GDD). Its
starting point is that two approaches which look unrelated address
essentially the same problem. Honest DiD is an identification approach:
it asks how large a violation of parallel trends, as a multiple of the
placebo evidence, a conclusion can tolerate. The LASSO is a
regularization approach: it shrinks regression coefficients toward zero
and eliminates the weaker ones first. Penalize the coefficient on the
treatment interaction more heavily than those on the placebo
interactions --- give it a \emph{handicap} --- and ask for the largest
handicap under which the treatment interaction still outlives every
placebo as the common penalty grows. The paper's two multipliers are the
answers to these two questions.

\textbf{Two multipliers from different conceptual frameworks.} The first
is a breakdown value, a concept of identification. It bounds the
unobservable bias of the treated cell by a multiple of the largest
placebo interaction the design displays and reports the largest multiple
under which the sign of the treatment effect survives. No penalty, no
shrinkage and no regularization path appear in its definition. It is
simply a ratio of regression coefficients: the coefficient on the
treatment interaction divided by the largest coefficient on a placebo
interaction, all taken from the long regression of the outcome on the
group and period effects and the four interactions together. The second
is a critical handicap, a concept of regularization. It asks how much
more heavily than a placebo's the coefficient on the treatment
interaction can be penalized in the LASSO and still be the last of the
four interaction coefficients shrunk permanently to zero. No comparison
of regression coefficients appears in its definition.

Each multiplier is in a sense a signal-to-noise ratio. ``Noise'' here is
not sampling error but the \emph{untreated interaction}: the part of a
group-by-period interaction that has nothing to do with treatment and
that parallel trends would set to zero. We call it noise because it
moves the interaction coefficients without any treatment behind it:
parallel trends assumes it away, and GDD instead measures it where it
can be seen. The 3-by-3 design contains four such untreated
interactions, one in each cell that carries an interaction coefficient.
Three sit in cells where no treatment can be present, so each placebo
coefficient measures its untreated interaction directly: the design
displays them. The fourth sits inside the treatment interaction, whose
coefficient measures the treatment effect plus that untreated
interaction, so that the two are confounded. Of the four noises, then,
three reveal themselves and one stays hidden. The multiplier is the
largest multiple of the largest revealed noise that the hidden noise may
be allowed to reach while the sign of the treatment effect, the signal,
remains identified. This is what distinguishes the problem from signal
extraction as usually posed: the noise scale is neither an estimated
variance nor a number imported from outside the data, but something read
off the design's own placebo cells, the largest departure from
additivity that the design displays in cells where no treatment can be
present. A multiplier of two says that the sign of the treatment effect
remains identified as long as the hidden untreated interaction is at
most twice the largest placebo magnitude: only a hidden interaction that
large could account for the whole treatment interaction, which is the
treatment effect plus that hidden interaction.

The central premise of the paper follows from this signal-to-noise
reading: a treatment interaction should be compared not with zero, but
with the non-treatment interactions that the same research design
reveals.

\textbf{The first contribution joins the two approaches in both
directions.} A breakdown value, which we write \(M_{B}\), is a statement
about an identified set, and a critical handicap, which we write
\(M_{H}\), is a statement about a penalized LASSO problem, and neither
definition mentions the other's subject matter. Yet each can be restated
in the other's terms. Take the breakdown value first. It starts from
identification, yet it can be read as a critical handicap. Begin with
the four long-regression coefficients and pull them toward zero with a
LASSO penalty, with the treatment coefficient penalized more heavily than
each placebo by a factor we call its handicap, and charge each coefficient for its departure from its own
long-regression value by the plain squared distance. The problem then
separates into four one-coefficient LASSO problems, whose solution is
the soft-thresholding rule of Donoho and Johnstone (1994), and the
treatment interaction survives longest exactly when the handicap is below the
breakdown value. The condition for the sign of the effect to be identified and the condition for the treatment interaction to outlive every placebo are the same inequality, read in two roles: the treatment interaction coefficient against a multiple of the largest placebo magnitude. On the identification side the multiple is \(M_{0}\), the bound on the hidden bias that the analyst judges plausible and fixes in advance; on the regularization side it is the handicap. The largest multiple that passes this comparison is the breakdown value \(M_{B}\). This holds in the separable problem. In the GDD LASSO, which keeps the off-diagonal entries of the Gram matrix, the same contest is decided by the short-regression coefficients, and the critical handicap is \(M_{H}\). The reason is that the LASSO always judges a coefficient by its correlation with the current residual. With no penalty every coefficient is active and the residual is that of the long regression; as the penalty grows and the others are set to zero, the residual returns to the outcome itself, so the last contest is decided by the short regressions.

Now take the critical handicap. It starts from regularization, yet it
can be read as a ratio of regression coefficients, just like the
breakdown value. The path, the penalty level and the asymmetry all drop
out in the end. What remains is the treatment coefficient divided by the
largest placebo coefficient, taken from four short regressions, each
regressing the outcome on a constant, the group and period effects, and
a single interaction, rather than from the long regression. Whichever
way the two are viewed, then, they share one form, and both are critical
handicaps of one family of penalized problems: a quadratic loss plus the
same handicapped LASSO penalty. The two members differ only in the loss.
If the loss is the ordinary sum of squared residuals of the long
regression, it can be rewritten, up to a constant, as a quadratic form
in the departure of the coefficient vector from its long-regression
estimate, with the Gram matrix of the interactions, net of the group and
period effects, as the weighting matrix. That matrix is never diagonal,
so the departures of different coefficients are weighed jointly; the
penalized problem is what we call the GDD LASSO, and its critical
handicap, \(M_{H}\), compares the short-regression coefficients. If the
Gram matrix is replaced by its diagonal, which becomes the identity once
each interaction is put on the scale of the outcome, each coefficient is
charged only for its own departure; the problem separates coefficient by
coefficient, its solution is the soft-thresholding rule of Donoho and
Johnstone (1994), and its critical handicap, \(M_{B}\), compares the
long-regression coefficients. Keeping the off-diagonal entries of the
weighting matrix gives \(M_{H}\); dropping them gives \(M_{B}\).

Every interaction is measured from a reference cell, and we follow one
convention throughout: the reference is the untreated cell nearest the
treated cell, the base control group in the period immediately before
treatment. In the 2-by-3 design this is the convention of Honest DiD,
which measures the treatment and placebo interactions from the period
just before treatment; GDD extends it to the group axis. It is also the
conservative choice. Measured from the nearest untreated cell, the
treated cell is compared with the cell it most closely resembles, which
makes a treatment effect hardest to reveal. Section 4.1 shows that
measuring from a farther cell credits part of the untreated drift to
treatment, and so makes the researcher overconfident about the
robustness of the effect.

\textbf{The second contribution generalizes honesty from the time axis
to the group axis, and to both.} Honest DiD measures the treatment
interaction against placebo evidence drawn from the time axis. A placebo
control group supplies a placebo along the group axis, and the resulting
3-by-2 design is covered by the same analysis as the 2-by-3 design of
Honest DiD once the roles of time and group are exchanged. A design with
placebos in both directions needs no separate restriction for each: a
single restriction caps the magnitude of the hidden untreated
interaction at a multiple of the largest placebo magnitude among all the
placebos the design supplies. In every design with two or more
interactions, the 2-by-3 design of Honest DiD and the 3-by-2 design
included, the long and the short regressions yield different interaction
coefficients; only the 2-by-2 design, with a single interaction, makes
them coincide. As long as none of the cells is empty, the interaction
variables remain linearly independent after the group and period effects
are removed but are never all mutually orthogonal, so each interaction's
coefficient changes when the others are left out, and \(M_{H}\) is never
the same function of the cell means as \(M_{B}\).

\textbf{The third contribution shows that collapsing an available design
makes a researcher overconfident.} Section 5 asks what happens when a
researcher whose data would support the two-direction design pools
untreated groups or pre-treatment periods. The answer depends on whether
the pooling leaves alone the untreated cell nearest treatment, from
which every interaction is measured. If it does, and the groups or
periods pooled together enter every cell in the same proportions, as in
a balanced panel, the multiplier can only be inflated above the one the
full design supports, in every design and in every sample. The inflation
is an artifact of the pooling; it does not reveal a stronger treatment
signal. Whenever the multiplier is so inflated, even the lower
confidence bound of the collapsed design, whatever the confidence level,
ends up above the full design's multiplier as the sample size grows. If
the pooling absorbs that reference cell, the collapse is harmless only
when the groups or periods it merges showed no interactions to begin
with. They are then alike: merging alike cells hides no difference among
them, so nothing is averaged away and the interactions the collapse
discards are zero. When they do show interactions, the merge averages
them away, and it tends to inflate the multiplier spuriously. Collapsing
an available design therefore makes a researcher overconfident about the
treatment signal, for certain in the first case and as a tendency in the
second. The extreme collapse pools every untreated group into one
control and every pre-treatment period into one, and leaves the
canonical 2-by-2 design. No placebo evidence is then left, the
multiplier is not even defined, and inference has to assume parallel
trends outright. Seen in this light, imposing parallel trends without
honesty is the limiting case of collapsing: it sets the hidden untreated
interaction to zero with no evidence to bound it, which amounts to
claiming robustness at every multiplier, and so makes a researcher
overconfident to the greatest possible degree.

\textbf{The fourth contribution treats the two multipliers as
estimands.} Section 6 treats \(M_{B}\) and \(M_{H}\) as objects to be
estimated. Both are point identified, so inference on them is ordinary
inference on a parameter, even though the treatment effect itself
remains only partially identified at any fixed multiplier. Estimated
from a sample, the multipliers carry sampling uncertainty, and because
the question that matters is how much robustness the design supports,
what matters is how small the multiplier could plausibly be: a lower
confidence bound. The usual tools fail here, because the ratio has kinks
at which neither the delta method nor the bootstrap of the ratio is
valid. Section 6.2 sidesteps the kinks. The sign of the treatment effect
is fixed in advance at the sign the study claims, so the test is
one-sided. The claim that this sign is robust at a given multiplier then
says that the treatment coefficient, taken with that sign, exceeds the
multiplier times the magnitude of every placebo coefficient. A magnitude
is the larger of a coefficient and its negative, so each placebo
contributes two linear inequalities, one with the placebo and one with
its negative, and both must hold whatever the placebo's value. With its
three placebos, the 3-by-3 design gives six. Each is checked by an
ordinary one-sided \(t\)-test of the null that it does not hold, so that
a rejection certifies it; the claim is certified when all six tests
reject, and the lower bound is the multiplier at which the first of them
fails to reject. The null hypothesis, that robustness at the given
multiplier fails, is the union of six events, one for each inequality
that might fail; the alternative, that robustness holds, is the
intersection of the six complementary events. To conclude wrongly that
robustness holds, all six tests must reject, including the test of an
inequality that in fact fails. The event that all six reject is
contained in the event that this single test rejects, so its probability
cannot exceed the level chosen for that one test, say 5 percent. Running
six tests therefore never inflates the risk of a false claim of
robustness; if anything, it lowers it.

Section 2 reviews the related literature, Section 3 sets out the design
and the regression, Section 4 develops the two multipliers, Section 5
applies the same restriction to designs whose placebos lie on the time
axis, the group axis or both, and shows what pooling groups or periods
does to the multipliers, Section 6 treats them as estimands and bounds
them from below, and Section 7 concludes; Appendix A collects the
proofs.

\hypertarget{related-literature}{%
\section{2. Related Literature}\label{related-literature}}

\hypertarget{parallel-trends-and-what-can-go-wrong}{%
\subsection{2.1 Parallel trends and what can go
wrong}\label{parallel-trends-and-what-can-go-wrong}}

Consider the canonical design with two groups,
\(G_{i} \in \{\text{control}, \text{treatment}\}\) for unit \(i\), and
two periods, \(t \in \{\text{pre}, \text{post}\}\), with treatment only
in the treatment group after it begins. Let \(Y_{it}(d)\) denote unit
\(i\)'s potential outcome in period \(t\) under treatment status
\(d \in \{0, 1\}\). The realized outcome is \(Y_{it}(1)\) for the
treatment group in the post period and \(Y_{it}(0)\) otherwise; that the
treatment group's realized outcome in the pre period is its untreated
outcome is the no-anticipation assumption. The difference-in-differences
contrast of observed means is
\(DD = \{E[Y_{i,\text{post}} \mid G_{i} = \text{treatment}] - E[Y_{i,\text{pre}} \mid G_{i} = \text{treatment}]\} - \{E[Y_{i,\text{post}} \mid G_{i} = \text{control}] - E[Y_{i,\text{pre}} \mid G_{i} = \text{control}]\}\),
and the average treatment effect on the treated is
\(ATT = E[Y_{i,\text{post}}(1) - Y_{i,\text{post}}(0) \mid G_{i} = \text{treatment}]\).
Then DD equals the ATT plus the difference between the two groups'
untreated trends,

\[DD = ATT + \left\{ E\left\lbrack Y_{i,\text{post}}(0) - Y_{i,\text{pre}}(0) \mid G_{i} = \text{treatment} \right\rbrack - E\left\lbrack Y_{i,\text{post}}(0) - Y_{i,\text{pre}}(0) \mid G_{i} = \text{control} \right\rbrack \right\}. \tag{2.1}\]

Parallel trends sets the term in braces to zero and delivers point
identification (Abadie, 2005; Roth et al., 2023). The term involves the
treated group's untreated path from
\(E\left\lbrack Y_{i,\text{pre}}(0) \mid G_{i} = \text{treatment} \right\rbrack\)
to
\(E\left\lbrack Y_{i,\text{post}}(0) \mid G_{i} = \text{treatment} \right\rbrack\).
Under no anticipation its starting point is the treated group's observed
pre-treatment mean, but its endpoint is counterfactual, so no data can
confirm the path. In the regression of Section 3 the treatment
interaction coefficient reports the sum of the ATT and this term, never
the two separately, and the problem is to discipline the term with what
the rest of the design displays.

A large literature has clarified what else can go wrong. Serial
correlation can make conventional standard errors severely understate
sampling uncertainty (Bertrand et al., 2004). Pre-trend tests may have
low power, and conditioning on not rejecting the tests distorts
subsequent estimation and inference (Roth, 2022). When treatment timing
varies, two-way fixed-effects estimators can weight heterogeneous
group-time effects badly, sometimes negatively (de Chaisemartin and
D'Haultfœuille, 2020), and already-treated units can serve as controls
for later-treated ones (Goodman-Bacon, 2021); under heterogeneous
dynamics, event-study coefficients can be contaminated by effects from
other periods (Sun and Abraham, 2021). Their interaction-weighted estimator targets the same cohort-time effect as Callaway and Sant'Anna (2021), through a regression saturated in cohort-by-relative-time interactions. Cohort-time estimators and doubly
robust methods address the estimation side of these problems (Callaway
and Sant'Anna, 2021; Sant'Anna and Zhao, 2020). Parallel trends may also
hold under one transformation of the outcome and fail under another. It holds on every monotone
transformation, the Box--Cox family included, only if the whole
distributions of untreated outcomes satisfy a parallel-trends condition,
as under random assignment of treatment or when those distributions do
not change over time. Outside such cases parallel trends is tied to the
transformation (Box and Cox, 1964; Roth and Sant'Anna, 2023). Synthetic control
methods are a different response to the same counterfactual problem,
constructing a weighted comparison unit from a donor pool (Abadie et
al., 2010; Arkhangelsky et al., 2021). None of these advances removes
the dependence on an assumption about counterfactual paths.

\hypertarget{honest-did-and-partial-identification}{%
\subsection{2.2 Honest DiD and partial
identification}\label{honest-did-and-partial-identification}}

Rambachan and Roth (2023) replace exact parallel trends with explicit
sensitivity restrictions. In their reduced form, the event-study
coefficient for each period equals the treatment effect in that period
plus the bias from a failure of parallel trends. A restriction on the
possible biases then delivers an identified set for the treatment
effect, and the relative-magnitudes restriction bounds the
post-treatment bias by a multiple of the largest pre-treatment deviation
the design displays. Two features of that construction matter here.
First, the bound is calibrated to evidence the design itself supplies,
rather than imported from outside the data. Second, what it reports is a
breakdown value: the largest multiple under which a qualitative conclusion
on the treatment effect still holds. The present paper builds on that
logic in three directions. It shows that the breakdown value is also the
critical handicap of a penalized problem, joining partial identification
to regularization; it draws the placebo evidence from the group axis as
well as the time axis, and from both at once; and it treats the
multiplier itself as an estimand, bounded from below with stated
confidence.

\hypertarget{regularization}{%
\subsection{2.3 Regularization}\label{regularization}}

The LASSO supplies the device through which the regularization idea is
implemented in this paper. Tibshirani (1996) introduced it as an
\(\ell_{1}\)-penalized least-squares estimator that shrinks coefficients
toward zero (shrinkage) and sets the weaker ones exactly to zero
(selection); Efron et al.~(2004) trace the LASSO estimates along the
path as the penalty varies, and Zou's (2006) adaptive LASSO gives each
coefficient its own penalty weight, which changes which coefficients
survive; the handicap of this paper is such an asymmetric weight. When
the regressors are orthogonal, the LASSO separates coefficient by
coefficient and is solved exactly by the soft-thresholding rule of the
signal-extraction literature (Donoho and Johnstone, 1994); the more
strongly the regressors are correlated, the further it departs from that
rule. Sections 4.3 to 4.5 show that the two multipliers of this paper
sit at the two ends of that contrast --- soft thresholding of the
long-regression coefficients for one, the LASSO of the correlated
interactions for the other --- so that the closer the residualized
interactions are to orthogonal, the closer the two multipliers are.

\hypertarget{the-gdd-framework}{%
\section{3. The GDD Framework}\label{the-gdd-framework}}

\hypertarget{the-3-by-3-design}{%
\subsection{3.1 The 3-by-3 design}\label{the-3-by-3-design}}

GDD begins with three groups and three periods; the construction extends
directly to designs with more groups or more periods, designs with fewer
are special cases, and the 3-by-3 case already contains every feature
needed here. Let \(g \in \{ 0,1,2\}\) and \(t \in \{ 0,1,2\}\).
Treatment occurs only in cell \((g,t) = (2,2)\), so \(g = 2\) is the
treated group and \(t = 2\) the post-treatment period. The two remaining
groups are both untreated and the two remaining periods are both
pre-treatment, and the labeling of each pair is fixed by one rule.

\textbf{The base cell is the nearest control cell.} Among the two
pre-treatment periods, \(t = 0\) is the one \emph{nearer} the treatment
period and \(t = 1\) the one farther from it; we call \(t = 0\) the
\emph{base control period} and \(t = 1\) the \emph{far pre-period}.
Among the two untreated groups, \(g = 0\) is the one \emph{nearer} the
treated group and \(g = 1\) the one farther from it; we call \(g = 0\)
the \emph{base control group} and \(g = 1\) the \emph{placebo control
group}. The regression of Section 3.2 measures every interaction from
the base cell \((0,0)\).

Along the time axis the labels follow nearness to treatment, not the
calendar. In calendar order the far pre-period \(t = 1\) comes first,
the base control period \(t = 0\) second and the post-treatment period
\(t = 2\) last. Section 4.1 explains why measuring from the nearest
untreated cell is the conservative choice.

Nearness in time is unambiguous: the base control period is the
pre-treatment period immediately preceding treatment, which is also the
period against which an event study normalizes. Nearness in group is a
substantive judgment about which untreated group resembles the treated
group more closely --- in geography, in composition, or in whatever
dimension the application makes salient --- and it is stated as part of
the design. Where the judgment is not obvious, Section 5.4 gives the
rule.

Figure 1 labels each cell by its \((g,t)\) position and names the four
cells that carry interaction terms.

\needspace{20\baselineskip}

\textbf{Figure 1. The 3-by-3 GDD geometry}

\begin{longtable}[]{@{}
  >{\raggedright\arraybackslash}p{(\columnwidth - 6\tabcolsep) * \real{0.2667}}
  >{\raggedright\arraybackslash}p{(\columnwidth - 6\tabcolsep) * \real{0.2667}}
  >{\raggedright\arraybackslash}p{(\columnwidth - 6\tabcolsep) * \real{0.2250}}
  >{\raggedright\arraybackslash}p{(\columnwidth - 6\tabcolsep) * \real{0.2250}}@{}}
\toprule\noalign{}
\begin{minipage}[b]{\linewidth}\raggedright
\end{minipage} & \begin{minipage}[b]{\linewidth}\raggedright
Base control period (\(t = 0\))
\end{minipage} & \begin{minipage}[b]{\linewidth}\raggedright
Far pre-period (\(t = 1\))
\end{minipage} & \begin{minipage}[b]{\linewidth}\raggedright
Post (\(t = 2\))
\end{minipage} \\
\midrule\noalign{}
\endhead
\bottomrule\noalign{}
\endlastfoot
\textbf{Base control} (\(g = 0\)) & \((0,0)\) base cell & \((0,1)\) &
\((0,2)\) \\
\textbf{Placebo control} (\(g = 1\)) & \((1,0)\) & C1×P1 (corner
placebo) & C1×Post (group placebo) \\
\textbf{Treated} (\(g = 2\)) & \((2,0)\) & Tr×P1 (time placebo) &
Tr×Post (treatment) \\
\end{longtable}

\begingroup\footnotesize\setlength{\parskip}{2pt}

\emph{Note:} Rows are groups and columns are periods. Columns are
ordered by nearness to treatment, not by calendar date: in calendar
order the far pre-period (\(t = 1\)) comes first, the base control
period (\(t = 0\)) second, and the post-treatment period (\(t = 2\))
last. Every interaction is measured from the base cell \((0, 0)\). C1
and Tr indicate the placebo control group and the treated group; P1 and
Post indicate the far pre-period and the post-treatment period; the
indicators are defined in Section 3.2.

\par\endgroup\medskip

For group \(g\) and period \(t\), with the potential outcomes
\(Y_{it}(d)\) of Section 2.1, define the expected potential outcome
\(\mu_{gt}(d) \equiv E\left\lbrack Y_{it}(d) \mid G_{i} = g \right\rbrack\),
for \(d \in \{ 0,1\}\). Let \(Y_{it}\) denote the realized outcome, the
potential outcome under the treatment actually received, \(Y_{it}(1)\)
in the treated-post cell and \(Y_{it}(0)\) elsewhere; that ``elsewhere''
includes the treated group's two pre-treatment cells is the
no-anticipation assumption, and let
\(\mu_{gt} \equiv E\left\lbrack Y_{it} \mid G_{i} = g \right\rbrack\)
denote its expected value, which is observable. Treatment occurs only in
cell \((2,2)\), so \(\mu_{gt} = \mu_{gt}(0)\) in every untreated cell,
whereas \(\mu_{22} = \mu_{22}(1)\) in the treated-post cell. The causal
effect in that cell is \(\theta = \mu_{22}(1) - \mu_{22}(0)\). The four
cells outside the base control group and the base control period are the
\emph{interaction cells} \(\mathcal{I} = \{1,2\} \times \{ 1,2\}\), and
the three untreated ones among them are the \emph{placebo cells}
\(\mathcal{P} = \mathcal{I} \smallsetminus \{(2,2)\}\). Every cell
carries a group-by-period interaction, but only four enter the
regression with coefficients of their own: the interactions of the five
reference cells, those in the base control group or the base control
period, are normalized to zero. Define the interaction contrasts

\[\gamma_{gt} = \left( \mu_{gt} - \mu_{g0} \right) - \left( \mu_{0t} - \mu_{00} \right),\quad\quad gt\in \mathcal{I}. \tag{3.1}\]

Each \(\gamma_{gt}\) is a two-by-two difference-in-differences: the
change in group \(g\) between period \(0\) and period \(t\), minus the
change in the base control group over the same interval. Thus
\(\gamma_{21}\) is the treated-versus-base-control pre-treatment
placebo, the object Honest DiD uses; \(\gamma_{12}\) is the
placebo-control-versus-base-control post-period placebo, its cross-group
analogue; and \(\gamma_{11}\) is the corner placebo, which sits where
the placebo control group meets the far pre-period. Because these three
cells are untreated, their interaction contrasts are functions entirely
of \(\mu_{gt}(0)\): they describe how untreated outcomes behave, without
ever involving the treatment.

The corner placebo has no counterpart in a one-dimensional design. It
involves neither the treated group nor the post-treatment period. Nor
does it measure either one-way effect, since the group and period
effects absorb both. It is a difference-in-differences before treatment,
and it records whether group differences and period changes simply add
up among the untreated cells, or whether they interact. We call any such
interaction \textbf{cross bias}, and the corner placebo is the quantity
that measures it.

The treatment interaction is different in kind. Writing
\(\gamma_{22}(0) \equiv \left( \mu_{22}(0) - \mu_{20} \right) - \left( \mu_{02} - \mu_{00} \right)\)
for the two-way interaction that would have prevailed in cell \((2,2)\)
absent treatment, the observable interaction decomposes as

\[\gamma_{22} = \theta + \gamma_{22}(0). \tag{3.2}\]

Equation (3.2) is the decomposition (2.1) written for the cells of the
3-by-3 design: the treatment interaction \(\gamma_{22}\) plays the role
of the difference-in-differences contrast, \(\theta\) that of the
average treatment effect on the treated, and \(\gamma_{22}(0)\) that of
the difference between the two groups' untreated trends, now measured
from the base cell. Conventional DiD sets \(\gamma_{22}(0) = 0\) by
parallel trends and reads \(\theta\) off \(\gamma_{22}\) directly.
Everything that follows is a way of using the three untreated
interactions to discipline \(\gamma_{22}(0)\) rather than assuming it
away.

We call \(\gamma_{22}(0)\) the \emph{untreated interaction} of the
treated-post cell; it is the bias that separates the observable
treatment interaction from the unobservable treatment effect. Every
placebo interaction is, by construction, an observable untreated
interaction. Write \(\gamma_{gt}(0)\) for the contrast (3.1) formed from
the untreated means \(\mu_{gt}(0)\), as \(\gamma_{22}(0)\) was formed
above. In the cells \(gt\in \mathcal{P}\) nothing is treated, so
\(\gamma_{gt} = \gamma_{gt}(0)\) is observable directly.

Smaller designs keep the labels of the 3-by-3 design. A design with two
groups uses \(g \in \{ 0,2\}\) and leaves \(g = 1\) empty; a design with
two periods uses \(t \in \{ 0,2\}\) and leaves \(t = 1\) empty. In every
design up to 3-by-3 the base cell is \((0,0)\), the treated cell
\((2,2)\) and the treatment interaction \(\gamma_{22}\). Larger designs
index groups \(0,\ldots,R\) and periods \(0,\ldots,C\). Their base cell
is still \((0,0)\), the base control group in the base control period,
from which every interaction is measured; the treated cell is \((R,C)\)
and the treatment interaction \(\gamma_{RC}\).

\hypertarget{regression-representation}{%
\subsection{3.2 Regression
representation}\label{regression-representation}}

A convenient saturated interaction representation is

\[Y_{it} = X_{it}^{'}\eta + \lambda_{t} + \kappa_{g} + \gamma_{11}\, C1 \times P1 + \gamma_{12}\, C1 \times Post + \gamma_{21}\, Tr \times P1 + \gamma_{22}\, Tr \times Post + u_{it}. \tag{3.3}\]

Here \(X_{it}\) is a vector of ordinary covariates with coefficient
vector \(\eta\), \(\lambda_{t}\) and \(\kappa_{g}\) are period and group
fixed effects, and \(u_{it}\) is the regression error. C1 is the
placebo-control-group indicator, Tr is the treated-group indicator, P1
is the far-pre-period indicator, and Post is the post-treatment
indicator. The four interaction coefficients are indexed by the cell
\((g,t)\) to which each belongs. Results that use only the residualized
interactions hold with or without covariates. The rest of the paper
develops the argument for the model without covariates; Appendix A.5
shows what changes when covariates are added.

Thus \(\gamma_{11}\), \(\gamma_{12}\), and \(\gamma_{21}\) are the three
placebo-interaction coefficients, while \(\gamma_{22}\) is the
treatment-interaction coefficient, all measured from the base cell
\((0,0)\). We call (3.3), in which the four interactions enter together,
the \emph{long} regression; a regression of the outcome on the group and
period effects and a single interaction is a \emph{short} regression.

\hypertarget{the-lasso-penalized-regression-and-the-penalty-weight-ratio}{%
\subsection{3.3 The LASSO penalized regression and the penalty-weight
ratio}\label{the-lasso-penalized-regression-and-the-penalty-weight-ratio}}

Write the long regression (3.3) in block form. In the population, let
\(Y\) be the outcome of an observation, a unit in a period, drawn at
random, \(W\) the random vector holding the intercept and the group and
period dummies, together with the ordinary covariates when the
regression includes them, and
\(Z = \left( Z_{11},Z_{12},Z_{21},Z_{22} \right)^{'}\) the random vector
of the four interaction-cell indicators, the only variables to be
penalized. Then \(Y = W^{'}\beta + Z^{'}\gamma + u\), where \(u\) is the
error vector. In the 3-by-3 design,
\(\gamma = \left( \gamma_{11},\gamma_{12},\gamma_{21},\gamma_{22} \right)^{'}\),
with the first three interaction coefficients serving as placebos and
\(\gamma_{22}\) the treated-post interaction.

\textbf{Residualization and the Gram matrix.} We write \(\widetilde{y}\)
and \({\widetilde{z}}_{gt}\) for the residuals from the linear
projections of \(Y\) and \(Z_{gt}\) on \(W\), and \(\widetilde{z}\) for
the column vector of the four residualized interactions. By the
Frisch--Waugh--Lovell (FWL) theorem, which holds for population
projections as it does for sample regressions, the interaction
coefficients can be computed from \(\widetilde{y}\) and
\(\widetilde{z}\) alone. The same holds for the whole LASSO path,
because the penalty falls only on the interaction coefficients and
leaves \(\beta\) free, as Appendix A.1 shows. The Gram matrix of the
residualized interactions is
\(G \equiv E\left\lbrack \widetilde{z}{\widetilde{z}}^{'} \right\rbrack\);
its diagonal entries
\(c_{gt} \equiv E\left\lbrack {\widetilde{z}}_{gt}^{2} \right\rbrack\)
are the column sizes. Section 4.5 shows that the residualized
interactions lose the orthogonality of the raw interaction indicators,
and that everything separating the two multipliers follows from it.

\textbf{Cells and tables.} An object indexed by \(gt\) is either a
number attached to that cell, such as the cell share \(p_{gt}\), the
probability that an observation falls in cell \((g,t)\), or the
coefficient \(\gamma_{gt}\), or a random variable, such as \(Z_{gt}\) or
\({\widetilde{z}}_{gt}\); without covariates the regressors depend on an
observation only through its cell, so such a variable can be read as a
table with one number per cell. For the raw indicator \(Z_{gt}\) the
table has a one in cell \((g,t)\) and zeros elsewhere; after
residualization the table has nonzero entries outside its own cell as
well. For two such variables, read as tables \(f_{1}\) and \(f_{2}\),
the inner product is a sum over the nine cells weighted by the cell
shares,
\(E\left\lbrack f_{1}f_{2} \right\rbrack = \sum_{g,t}^{}p_{gt}f_{1}(g,t)f_{2}(g,t)\),
so two tables are orthogonal exactly when the variables they represent
are.

\textbf{Putting the interactions on a common scale.} An interaction
coefficient is a difference-in-differences of cell means, measured in
the units of the outcome whatever the cell shares, by Lemma A.1, whereas
the column size \(c_{gt}\) depends only on the cell shares. Section 4.4
shows that the penalty level at which an interaction first enters the
path is its covariance with the residualized outcome, and that
covariance is proportional to the column size \(c_{gt}\) of the cell the
interaction rests on: it equals \(c_{gt}\) times the interaction's
coefficient in its short regression. We divide each residualized
interaction column by its size, working with
\({\widetilde{z}}_{gt}/c_{gt}\). Rescaling a regressor and reweighting
its penalty are equivalent. If the coefficient of
\({\widetilde{z}}_{gt}/c_{gt}\) is written
\(\delta_{gt} = c_{gt}\gamma_{gt}\), the fit is unchanged, since
\(\left( {\widetilde{z}}_{gt}/c_{gt} \right)\left( c_{gt}\gamma_{gt} \right) = {\widetilde{z}}_{gt}\gamma_{gt}\),
and a penalty \(w\left| \delta_{gt} \right|\) equals
\(c_{gt}w\left| \gamma_{gt} \right|\), since \(c_{gt} > 0\). The two
problems are therefore the same problem written in different units, and
we move between the two descriptions as convenient: the rescaled columns
make every baseline weight equal to one, and the original coefficients
\(\gamma_{gt}\) keep the outcome scale in view.

\textbf{The GDD LASSO.} As in any LASSO, the penalty falls on
coefficients. On the common scale just described, let the coefficient on
every placebo interaction carry penalty weight one and the coefficient
on the treatment interaction weight \(\nu\), \emph{its handicap}; when the context is a
penalty, ``the treatment interaction'' and ``a placebo interaction''
below are shorthand for these coefficients. In terms of the original
coefficients the penalized objective is

\[\min_{\beta,\gamma}\ \frac{1}{2}E\left\lbrack \left( Y - W^{'}\beta - Z^{'}\gamma \right)^{2} \right\rbrack + \alpha\left( \sum_{gt\in \mathcal{P}}^{}c_{gt}\left| \gamma_{gt} \right| + \nu\, c_{22}\left| \gamma_{22} \right| \right), \tag{3.4}\]

where \(\alpha \geq 0\) is the overall penalty level. Note that only the
interactions are penalized; the main effects in \(W\) are left free. We
call (3.4) the GDD LASSO: the long regression (3.3) with an \(\ell_{1}\)
penalty on the interaction coefficients alone, the treatment coefficient
carrying \(\nu\) times the weight of each placebo coefficient. Throughout,
the term names this penalized problem; its solutions as \(\alpha\)
varies form the GDD LASSO path, and the sample GDD LASSO is its sample
counterpart. In applications, including the companion paper (Ryu,
2026b), the name also covers the whole procedure built on this problem:
the penalized regression together with the lower bounds of Section 6 and
the tests from which they are read. The handicap

\[\nu \equiv \frac{\text{penalty weight on the treatment interaction}}{\text{common penalty weight on each placebo interaction}},\]

is the factor by which the treatment coefficient is penalized more
heavily than a placebo coefficient. As the common penalty \(\alpha\)
rises from zero, at which the coefficients are the long-regression
coefficients \(\gamma_{gt}\), every interaction is eventually driven to
zero along the regularization path.

In a sample of \(n\) observations, the observations are stacked into
bold vectors and matrices, \(\mathbf{y}\), \(\mathbf{W}\),
\(\mathbf{Z}\) and their residualized versions
\(\widetilde{\mathbf{y}}\) and \(\widetilde{\mathbf{Z}}\), expectations
are replaced by sample averages, and the resulting quantities carry
hats:
\(\widehat{G} = {\widetilde{\mathbf{Z}}}^{'}\widetilde{\mathbf{Z}}/n\),
with diagonal entries \({\widehat{c}}_{gt}\), and the sample GDD LASSO
replaces the first term of (3.4) by
\(\parallel \mathbf{y} - \mathbf{W}\beta - \mathbf{Z}\gamma \parallel^{2}/2n\).
Section 6 and the Appendix work with these.

\hypertarget{the-logic-of-the-framework-in-one-picture}{%
\subsection{3.4 The logic of the framework in one
picture}\label{the-logic-of-the-framework-in-one-picture}}

Figure 2 traces the two concepts of this paper from their separate
starting points to the place where they meet. The breakdown value starts
from identification: it bounds the hidden untreated interaction of the
treated cell by the placebo evidence the design displays. The critical
handicap starts from regularization: it penalizes the treatment
coefficient more heavily than the placebo coefficients in a GDD LASSO.
Both take the four interactions of Section 3.1 as their entire input,
each turns out to be an object of the other kind, and both end as the
treatment coefficient divided by the largest placebo coefficient. The
ratio has the same form; what differs is the regression that yields the
coefficients. \(M_{B}\) is the ratio from the four interactions in a single long
regression, \(M_{H}\) the ratio from four short regressions, and because the
regressions differ, so do the coefficients and their values.

\needspace{20\baselineskip}

\textbf{Figure 2. The two starting points of the GDD framework and where
they meet}

\begin{center}\begingroup\def\baselinestretch{1}\normalsize
\begin{tikzpicture}[x=1in,y=1in,font=\footnotesize,
  box/.style={draw=black!45,line width=0.4pt,align=left,inner sep=4pt,text width=2.45in},
  key/.style={draw=black,line width=0.7pt,fill=black!6,align=center,inner sep=4pt,text width=2.45in},
  wide/.style={draw=black,line width=0.7pt,align=left,inner sep=5pt,text width=5.6in},
  cell/.style={draw=black!60,line width=0.4pt,minimum width=1.0in,minimum height=0.32in,align=center,inner sep=1pt,font=\scriptsize},
  arr/.style={-{Stealth[length=4pt]},line width=0.5pt,black!70}]
\node at (2.9,0.42) {\small The saturated 3-by-3 regression supplies four group-by-period interactions};
\node[cell] (c11) at (2.4,0.08) {$\gamma_{11}$\\corner placebo};
\node[cell] (c12) at (3.4,0.08) {$\gamma_{12}$\\group placebo};
\node[cell] (c21) at (2.4,-0.24) {$\gamma_{21}$\\time placebo};
\node[cell,fill=blue!8] (c22) at (3.4,-0.24) {$\gamma_{22}$\\treatment + bias};
\node[font=\scriptsize,anchor=west] at (4.0,-0.08) {three placebos, one treatment};
\node (hl) at (1.45,-0.75) {\textsc{Identification} $\cdot$ Section 4.1};
\node[font=\scriptsize] at (1.45,-0.9) {how large a violation is tolerable?};
\node (hr) at (4.35,-0.75) {\textsc{Regularization} $\cdot$ Section 4.2};
\node[font=\scriptsize] at (4.35,-0.9) {how heavy a penalty handicap is survivable?};
\draw[arr] (2.4,-0.42) -- (1.45,-0.66);
\draw[arr] (3.4,-0.42) -- (4.35,-0.66);
\node[box,anchor=north] (l1) at (1.45,-1.0) {Bound the unobservable untreated interaction $\gamma_{22}(0)$ of the treated cell by $M_0$ times the largest placebo interaction the design displays (Assumption MP)};
\node[box,anchor=north] (l2) at ([yshift=-0.16in]l1.south) {Sharp identified interval for the treatment effect $\theta$; the sign survives while $M_0$ stays below a critical value};
\node[key,anchor=north] (l3) at ([yshift=-0.16in]l2.south) {\small Breakdown value $M_B$, equation (4.2)\\[-1pt]{\scriptsize no penalty, no path, no shrinkage in its definition}};
\node[box,anchor=north] (r1) at (4.35,-1.0) {Penalize the interaction coefficients and leave the group and period effects free, the treatment coefficient penalized more heavily than each placebo: the handicap};
\node[box,anchor=north] (r2) at ([yshift=-0.16in]r1.south) {Raise the common penalty: there is a largest handicap under which the treatment interaction is the last to go};
\node[key,anchor=north] (r3) at ([yshift=-0.16in]r2.south) {\small Critical handicap $M_H$, equation (4.5)\\[-1pt]{\scriptsize no comparison of interaction coefficients in its definition}};
\draw[arr] (l1) -- (l2); \draw[arr] (l2) -- (l3);
\draw[arr] (r1) -- (r2); \draw[arr] (r2) -- (r3);
\draw[line width=0.5pt,black!70] (l3.south) -- ++(0,-0.14) coordinate (lc) -- (lc -| r3.south) -- (r3.south);
\node[font=\scriptsize,fill=white,inner sep=1pt] at (2.9,0 |- lc) {each turns out to be an object of the other kind};
\path (lc) ++(0,-0.26) coordinate (l4top);
\draw[arr] ($(2.3,0 |- lc)+(0,-0.07)$) -- (2.3,0 |- l4top);
\draw[arr] ($(3.5,0 |- lc)+(0,-0.07)$) -- (3.5,0 |- l4top);
\node[box,anchor=north] (l4) at (1.45,0 |- l4top) {$M_H$ is a ratio from four short regressions of the outcome on the group and period effects and one interaction at a time. The path, the penalty level and the asymmetry all vanish (Corollary 1, Section 4.4)};
\node[box,anchor=north] (r4) at (4.35,0 |- l4top) {$M_B$ is a critical handicap too: charge each coefficient for its distance from its own long-regression value. The problem is a separable LASSO, solved by soft thresholding (Proposition 1, Section 4.3)};
\draw[line width=0.5pt,black!70] (l4.south) -- ++(0,-0.12) coordinate (lb) -- (lb -| r4.south) -- (r4.south);
\path (lb) ++(0,-0.18) coordinate (wtop);
\draw[arr] (2.9,0 |- lb) -- (2.9,0 |- wtop);
\node[wide,anchor=north] at (2.9,0 |- wtop) {\centering\small Common ground: the same ratio form, different coefficients (Section 4.5)\par\smallskip\raggedright\scriptsize Both are $|$treatment$|$ / max $|$placebo$|$. $M_B$: the ratio from the four interactions in a single long regression. $M_H$: the ratio from four short regressions. Every interaction is measured from the base cell: the last pre-treatment period and the untreated group nearer the treated one. In the 2-by-3 design $M_B$ is the Honest-DiD breakdown value itself; in the 3-by-2 and 3-by-3 designs it extends that value to the group axis and to both axes. Once the group and period effects are removed the interactions are never all orthogonal (Proposition 3), so the long and the short regressions give different coefficients, and the two multipliers are never the same function of the cell means.};
\end{tikzpicture}
\endgroup\end{center}

\begingroup\footnotesize\setlength{\parskip}{2pt}

\emph{Note:} On the left, the placebo evidence bounds the unobservable
bias of the treated cell, giving the breakdown value \(M_{B}\). On the
right, the treatment coefficient is handicapped in a LASSO-penalized
regression, giving the critical handicap \(M_{H}\). Each turns out to be
an object of the other kind: both divide the treatment coefficient by
the largest placebo coefficient. \(M_{B}\) is the ratio from the four
interactions in a single long regression; \(M_{H}\) is the ratio from four short
regressions. The form is the same; the coefficients differ.

\par\endgroup\medskip

\hypertarget{the-breakdown-value-and-the-critical-handicap}{%
\section{4. The Breakdown Value and the Critical
Handicap}\label{the-breakdown-value-and-the-critical-handicap}}

Sections 4.1 and 4.2 define the two multipliers from their own starting
points, and Sections 4.3 and 4.4 show that each also arrives where the
other began. The breakdown value \(M_{B}\) starts from identification:
it is the largest multiple \(M_{0}\) under which the identified set for
\(\theta\), an interval centered at the treatment interaction with
half-width \(M_{0}\) times the largest placebo magnitude, excludes zero.
Because every interaction contrast is a coefficient of the saturated
(long) regression, that condition takes the form of a ratio of
long-regression coefficients, the magnitude of the treatment coefficient
over the largest placebo magnitude; Section 4.3 shows that the same
ratio is also the critical handicap of a separable LASSO problem, one
whose solution is the soft-thresholding rule of Donoho and Johnstone
(1994).

The critical handicap \(M_{H}\) starts from regularization: it is the
largest handicap under which the treatment coefficient is the last to be
shrunk to zero; Section 4.4 shows that it, too, takes the form of a
ratio of regression coefficients, now from the four short regressions,
with no path, no penalty level and no asymmetry left. Both thus end as
the treatment coefficient divided by the largest placebo coefficient in
magnitude, \(M_{B}\) from the long regression, in which the four
interactions enter together, and \(M_{H}\) from the short regressions,
in which each enters alone; Section 4.5 shows why the two differ.

Throughout, \(M_{0}\) denotes the multiple of the largest placebo that the
hidden bias of the treated cell is assumed not to exceed, a judgment the analyst
fixes in advance; \(\nu\) denotes the handicap, a penalty weight; and
\(M_{B}\) and \(M_{H}\) are the two critical values. Like the bound
\(\delta\) of Manski and Pepper (2018), \(M_{0}\) is a judgment no data
can make. What the design supplies is a scale on which to make it, the
largest placebo. The judgment is then about a multiple of what the design
displays, not an amount in the units of the outcome.

The comparison with Manski and Pepper (2018) is worth spelling out.
They study the effect of right-to-carry gun laws on crime, comparing
Virginia, which adopted such a law in 1989, with Maryland and Illinois.
Earlier estimates had swung widely with small changes in data and
specification. Instead of an exact invariance assumption, they assume
only that the variation over time, the variation across states and the
difference-in-differences variation do not exceed \(\delta\), measured in
the units of the outcome, crimes per 100,000 persons. With
\(\delta = 0\) the usual difference-in-differences returns; as
\(\delta\) grows, the identified set widens until the sign is lost. To
calibrate \(\delta\), they measure the variation in each pair of adjacent
years before 1989 and take the largest as a starting point, while warning
that it does not validate the assumption. This is akin to taking the
largest pre-treatment placebo as the yardstick. For the
difference-in-differences bound it corresponds to the relative-magnitudes
restriction of Rambachan and Roth (2023) with \(\bar{M} = 1\), stated in
the units of the outcome.

GDD differs in three ways. First, their placebos lie in effect on the
time axis only. The interstate bound restricts levels, not trends, and
nothing plays the role of the group or corner placebo. Second, the
calibrated maximum is a starting point outside the assumption, which is
stated as an absolute amount. In GDD the largest placebo \(P\) enters
the restriction itself, and the judgment is a unit-free multiple
\(M_{0}\). Third, they report identified sets as \(\delta\) varies. GDD
reports the largest multiple under which the sign survives, \(M_{B}\),
and its lower confidence bound. Sections 4 and 5
work with population quantities, except where a sample is named. When a
population coefficient appears as the argument of an optimization
problem, \(\gamma\) denotes the running argument and \(\gamma^{0}\) its
true value; elsewhere, where no confusion can arise, the true value is
written simply \(\gamma\). In a sample problem \(\gamma\) is again the
running argument, and its minimizer, the estimate, carries a hat,
\(\widehat{\gamma}\). Replacing population moments by sample moments
gives the estimates of every quantity defined below, likewise written
with hats: \({\widehat{M}}_{B}\) is the same ratio of long-regression
estimates, \({\widehat{M}}_{H}\) the same ratio of short-regression
estimates, and every statement of Section 4 holds for the estimates as
it does for the parameters. The estimates carry sampling uncertainty
that the parameters do not. Because the question is how much robustness
a design supports, what matters is how small the multiplier could
plausibly be. Section 6 reports a one-sided lower confidence bound for
it.

\hypertarget{the-breakdown-value}{%
\subsection{4.1 The breakdown value}\label{the-breakdown-value}}

By (3.2) the treatment interaction is the causal effect plus the
untreated interaction \(\gamma_{22}(0)\), which is unobservable.

\textbf{What the design displays where no treatment can be present.} The
placebo interactions contain no treatment effect by construction, so
they show how large an untreated interaction can be for reasons that
have nothing to do with treatment. Write

\[P \equiv \max_{gt\in \mathcal{P}}\left| \gamma_{gt} \right|\]

for the largest placebo magnitude, the maximum being over the placebo
cells \(\mathcal{P}\) the design supplies. In the 3-by-3 design \(P\) is
the largest of three magnitudes; in the 2-by-3 design it is
\(\left| \gamma_{21} \right|\), the deviation displayed by the far
pre-treatment period, and in the 3-by-2 design
\(\left| \gamma_{12} \right|\), the deviation displayed by the placebo
control group. The unobservable bias is bounded by a multiple of \(P\).

\textbf{Assumption MP (maximum-placebo restriction).} \emph{For a
multiple} \(M_{0} \geq 0\)\emph{, fixed in advance, the untreated interaction of the
treated-post cell is at most} \(M_{0}\) \emph{times the largest placebo
interaction:} \(\left| \gamma_{22}(0) \right| \leq M_{0}P\)\emph{.}

The unobservable untreated interaction is assumed no larger than \(M_{0}\)
times the largest untreated interaction the design displays. With
\(M_{0} = 1\), absent treatment, the treated-post cell would have displayed
an interaction no larger than the largest one the untreated cells
actually display; \(M_{0} = 0\), equivalently \(\gamma_{22}(0) = 0\), is
exact parallel trends.

\textbf{The breakdown value.} Since
\(\theta = \gamma_{22} - \gamma_{22}(0)\), the values of \(\theta\) that
Assumption MP allows form the interval

\[\Theta(M_{0}) = \left\lbrack \gamma_{22} - M_{0}P,\ \gamma_{22} + M_{0}P \right\rbrack, \tag{4.1}\]

centered at the treatment interaction with half-width \(M_{0}P\). It is the
sharp identified set: every value in it can arise, since any bias in
\(\lbrack - M_{0}P,\ M_{0}P\rbrack\) is permitted and nothing else in the cell
means restricts it. The sign of the effect is identified when \(M_{0}\) is
below

\[M_{B} = \frac{\left| \gamma_{22} \right|}{P},\quad\quad P > 0. \tag{4.2}\]

This is the breakdown value: the largest multiple of the design's own
placebo evidence \(P\) that the unobservable bias,
\(\left| \gamma_{22}(0) \right|\), can be allowed to reach while the
sign of the effect stays identified. In a design with a single
pre-treatment placebo it is the Honest-DiD breakdown value of Rambachan
and Roth (2023). \(M_{B}\) is thus a ratio of coefficients of the long
regression (3.3), in which the four interactions enter together: the
coefficient on the treatment interaction divided by the largest
coefficient on a placebo interaction.

Nothing in the derivation of (4.2) involves a penalty, a path or any
shrinkage. Section 4.3 nevertheless shows that \(M_{B}\) is the critical
handicap of a penalized problem.

\textbf{Why the base cell is the nearest control cell.} Take a 2-by-3
design with a single pre-treatment placebo and suppose the far
pre-period were the base. The change of reference replaces
\(\left( \gamma_{21},\gamma_{22} \right)\) by

\[\begin{bmatrix}
 - \gamma_{21} \\
\gamma_{22} - \gamma_{21}
\end{bmatrix} = H\begin{bmatrix}
\gamma_{21} \\
\gamma_{22}
\end{bmatrix},\quad\quad H = \begin{bmatrix}
 - 1 & 0 \\
 - 1 & 1
\end{bmatrix},\]

and \(H^{2} = I\), so the two codings carry the same information but
report different multipliers: the placebo magnitude in the denominator
is unchanged while the numerator becomes
\(\left| \gamma_{22} - \gamma_{21} \right|\). With
\(x = \gamma_{22}/\gamma_{21}\) the far-base multiplier is \(|x - 1|\)
against \(M_{B} = |x|\). Both \(\gamma_{21}\) and \(\gamma_{22}(0)\) are
measured from the base control period: \(\gamma_{21}\) looks back to the
far pre-period, and \(\gamma_{22}(0)\) looks ahead to the post-treatment
period. Read in calendar order, the untreated gap first changes by
\(- \gamma_{21}\) and then by \(\gamma_{22}(0)\). Suppose the change
keeps the same direction along the calendar, with no reversal at the
base control period. Then \(\gamma_{22}(0)\) shares the sign of
\(- \gamma_{21}\). If, in addition, the treatment effect does not
reverse the sign of the treatment interaction, so that \(\gamma_{22}\)
shares the sign of \(\gamma_{22}(0)\), then \(x \leq 0\) and
\(|x - 1| = |x| + 1\): the far base adds exactly one, because it credits
the treatment with the drift between the two pre-treatment periods. More
generally \(|x - 1| > |x|\) whenever \(x < 1/2\), and the two never
differ by more than one. The same argument applies along the group axis.
The nearer untreated period and group are therefore the conservative
base, and everything that follows is measured from that base cell, the
untreated cell nearest the treated cell. Along the time axis nearness is
always well defined, so the base control period is fixed. Along the
group axis the base control group is the untreated group nearer the
treated one when nearness is clear. When it is not, each of the two
untreated groups is used in turn to form the base cell, together with
the base control period, the results are compared, and the less
favorable of the two is reported: the conservative choice, which Section
5.4 calls the adverse reading.

\hypertarget{the-critical-handicap}{%
\subsection{4.2 The critical handicap}\label{the-critical-handicap}}

\textbf{The penalized problem.} In the GDD LASSO the treatment
coefficient is penalized \(\nu\) times as heavily as a placebo coefficient
on the common scale of Section 3.3; we call \(\nu\) the treatment
interaction's handicap, as in a handicap race, with one
difference: the favorite carries not a fixed amount of extra weight but
\(\nu\) times the weight that every other runner carries. The handicap is a
penalty weight, not a bound on any bias; Section 4.3 shows how the two meet. The breakdown
value of Section 4.1 is defined through a counterfactual, the
interaction the treated cell would have displayed without treatment. The
question of this section involves no counterfactual at all: it asks only
how a penalized regression treats the coefficients it estimates.

\textbf{What the penalized problem measures.} By the FWL reduction of
Section 3.3, the least-squares loss is, up to a constant, a weighted
squared distance from the long-regression coefficients:
\(\frac{1}{2}E\left\lbrack \left( \widetilde{y} - {\widetilde{z}}^{'}\gamma \right)^{2} \right\rbrack = \frac{1}{2}\left( \gamma - \gamma^{0} \right)^{'}G\left( \gamma - \gamma^{0} \right) + \text{const}\),
as Appendix A.2 shows. Adding the penalty, the GDD LASSO is the problem

\[\min_{\gamma}\ \frac{1}{2}\left( \gamma - \gamma^{0} \right)^{'}G\left( \gamma - \gamma^{0} \right) + \alpha\sum_{gt\in \mathcal{I}}^{}w_{gt}\left| \gamma_{gt} \right|, \tag{4.3}\]

with \(w_{gt} = c_{gt}\) for the placebos and \(w_{22} = \nu c_{22}\) for
the treatment interaction. The first term charges for pulling the
running coefficients \(\gamma\) away from their true values
\(\gamma^{0}\), in the distance weighted by \(G\); the second charges
for keeping them away from zero. Because \(G\) is positive definite, by
Proposition 3, the solution \(\gamma(\alpha)\) is unique at every
\(\alpha \geq 0\), and these solutions form the regularization path. In
a sample the same identity holds with \(\widehat{\gamma}\) and
\(\widehat{G}\) in place of \(\gamma^{0}\) and \(G\), where, as in
Sections 3.3 and 4, \(\widehat{\gamma}\) is the vector of
long-regression estimates and
\(\widehat{G} = {\widetilde{\mathbf{Z}}}^{'}\widetilde{\mathbf{Z}}/n\)
the sample Gram matrix.

\textbf{Hitting times and outliving.} As the common penalty \(\alpha\)
increases, each coefficient is eventually driven to zero, but not
necessarily for good the first time it gets there: when the regressors
are correlated, a coefficient that has reached zero may become nonzero
again at a higher penalty. Its \emph{first} hitting time, the smallest
penalty at which it is zero, therefore need not mark its permanent
elimination, and we use the \emph{last} one instead. For interaction
\(gt\), define the permanent zero-hitting time as the smallest penalty
level beyond which the coefficient remains zero:

\[\tau_{gt} \equiv \inf\{ a \geq 0:\gamma_{gt}(\alpha) = 0\ \text{ for every }\alpha \geq a\}. \tag{4.4}\]

It is the last time the coefficient reaches zero, equivalently the
supremum of the penalty levels at which it is nonzero, and it coincides
with the first hitting time whenever the coefficient never becomes
nonzero again. Because the solution is unique at every \(\alpha\),
raising \(\alpha\) from zero and lowering it from infinity trace the
same path, once forward and once backward, so \(\tau_{gt}\) is also the
level at which interaction \(gt\) first appears as \(\alpha\) falls. The
order of the first hitting times as \(\alpha\) rises need not be the
reverse of the order of first appearance as \(\alpha\) falls; the order
of the permanent hitting times always is, which is why the definition
uses them. A larger hitting time means that the interaction withstands a
stronger penalty before being permanently eliminated. Section 4.4 shows
which interaction survives longest. Below, ``hitting time'' means the
permanent zero-hitting time. We say that the treatment interaction
\emph{outlives} a placebo when its hitting time is the larger of the
two.

\textbf{The handicap question.} The heavier the handicap, the sooner the
treatment coefficient is permanently eliminated, so there is a largest
handicap the treatment coefficient can carry and still eventually
outlive every placebo. Define

\[M_{H} \equiv \sup\left\{ \nu \geq 0:\tau_{22} > \tau_{gt}\ \text{ for every }gt\in \mathcal{P} \right\}. \tag{4.5}\]

Below \(M_{H}\) the treatment interaction is the last of the four to be
shrunk permanently to zero; above it, some placebo outlives it.

\hypertarget{the-breakdown-value-is-a-critical-handicap}{%
\subsection{4.3 The breakdown value is a critical
handicap}\label{the-breakdown-value-is-a-critical-handicap}}

\(M_{B}\) was defined in Section 4.1 without a penalty of any kind. It
nevertheless turns out to be the critical handicap of a penalized
problem.

\textbf{A separable LASSO problem and its soft-thresholding solution.}
Keep a weighted penalty, with weights \(w_{gt}\) to be chosen below, but
replace the weighted distance in (4.3) by the plain squared distance
from the true values \(\gamma^{0}\), so that pulling a coefficient away
from its true value costs the same in every coordinate.

\[\min_{\gamma}\ \frac{1}{2} \parallel \gamma - \gamma^{0} \parallel^{2} + \alpha\sum_{gt\in \mathcal{I}}^{}w_{gt}\left| \gamma_{gt} \right|, \tag{4.6}\]

with weight one on each placebo and weight \(\nu\) on the treatment
coefficient. Because a squared Euclidean distance separates across
coordinates, (4.6) splits into four one-coefficient problems, each
solved by the soft-thresholding rule of Donoho and Johnstone (1994):
coordinate \(gt\) is moved toward zero by \(\alpha w_{gt}\) and set to
zero once it arrives. The hitting times of (4.4) are therefore

\[\tau_{gt} = \frac{\left| \gamma_{gt}^{0} \right|}{w_{gt}}. \tag{4.7}\]

Writing the true values simply as \(\gamma\) again, the placebos'
hitting times are \(|\gamma_{gt}|\) and the treatment coefficient's is
\(|\gamma_{22}|/\nu\). The treatment interaction outlives every placebo if
and only if \(|\gamma_{22}|/\nu > P\). For \(\nu > 0\) this is equivalent to
\(\nu < |\gamma_{22}|/P = M_{B}\); at \(\nu = 0\) the treatment coefficient
carries no penalty and outlives every placebo if and only if
\(\gamma_{22} \neq 0\), that is, if and only if \(M_{B} > 0\). The
breakdown value is a critical handicap after all.

\textbf{One family of problems, two weighting matrices.} The GDD LASSO
(4.3) weights the distance by \(G\). Replace \(G\) by its diagonal
\(D = \operatorname{diag}\left( c_{gt} \right)\), that is, delete its
off-diagonal entries. The problem then separates coordinate by
coordinate. Since each coordinate's penalty weight is proportional to
its column size, dividing the term of coordinate \(gt\) by \(c_{gt}\)
leaves its solution unchanged, turns \(D\) into the identity, and turns
the weights into one and \(\nu\): what remains is (4.6). The two
multipliers are therefore the critical handicaps of a general
penalization problem

\[\min_{\gamma}\ \frac{1}{2}\left( \gamma - \gamma^{0} \right)^{'}A\left( \gamma - \gamma^{0} \right) + \alpha\sum_{gt\in \mathcal{I}}^{}w_{gt}\left| \gamma_{gt} \right|,\quad\quad A\ \text{symmetric positive definite},\]

at \(A = D\) and \(A = G\) respectively. One lemma about the
high-penalty end of the path, Lemma A.2, proved for a general \(A\) in
Appendix A.3.2, settles which coefficient survives longest in either
problem. With \(A = D\) it compares the long-regression coefficients and
yields \(M_{B}\), the breakdown value; with \(A = G\) it compares the
short-regression coefficients and yields \(M_{H}\). The two problems
differ only in whether the off-diagonal entries of \(G\) are dropped or
kept. Those off-diagonal entries never all vanish.

\textbf{Proposition 1 (the breakdown value is a critical handicap).}
\emph{Consider any of the designs of Section 3, with} \(P > 0\)\emph{.
Give each placebo coefficient penalty weight one and the treatment
coefficient weight} \(\nu\)\emph{, the handicap, and solve the separable LASSO problem
(4.6).}

\emph{(a) The regularization side. The treatment interaction outlives
every placebo if and only if} \(\nu < M_{B}\)\emph{, and at} \(\nu = M_{B}\)
\emph{the treatment interaction and the largest placebo reach zero
together.}

\emph{(b) The identification side. Under Assumption MP, the sign of}
\(\theta\) \emph{is identified if and only if} \(M_{0} < M_{B}\)\emph{. The
largest survivable handicap (derived from the regularization problem)
and the breakdown value (derived from the identification problem) are
therefore the same number.}

Parts (a) and (b) are the same inequality,
\(\left| \gamma_{22} \right| > \nu P\) and \(\left| \gamma_{22} \right| > M_{0}P\), with the multiple of \(P\) in two roles, read once on the hitting times
(4.7) and once on the identified set (4.1).

Proposition 1 is the paper's first result. It gives the handicap a
meaning in terms of identification. The treatment interaction is the
treatment effect plus the hidden untreated interaction,
\(\gamma_{22} = \theta + \gamma_{22}(0)\). In the separable problem
(4.6), a handicap \(\nu\) lets the treatment interaction survive every
placebo exactly when \(\left| \gamma_{22} \right| > \nu P\). Under
Assumption MP, guarding against a hidden part as large as \(M_{0}P\) leaves
the sign of \(\theta\) identified exactly when \(\left| \gamma_{22} \right| > M_{0}P\). A handicap thus plays the role of a bias bound of the same
multiple of the largest placebo: raising either raises the bar that
\(\left| \gamma_{22} \right|\) must clear, the one to outlive the placebos,
the other to keep the sign of the treatment effect, and \(M_{B}\) is the
highest bar it clears.

\hypertarget{the-critical-lasso-handicap-is-a-ratio-of-short-regression-coefficients}{%
\subsection{4.4 The critical LASSO handicap is a ratio of short
regression
coefficients}\label{the-critical-lasso-handicap-is-a-ratio-of-short-regression-coefficients}}

\(M_{H}\) was defined through a regularization path and an asymmetric
penalty; this section shows that neither is needed to compute it. The
first step removes the path. Which interaction survives the largest
common penalty is decided at the high-penalty end of the path, where
every coefficient except the first to enter is still zero, so nothing
that happens further down the path (as the penalty decreases) matters.
The second step removes the asymmetry: the critical handicap turns out
to be a ratio of short regression coefficients.

\textbf{Proposition 2 (what survives longest).} \emph{Let}
\(s_{gt} = E\left\lbrack {\widetilde{z}}_{gt}\widetilde{y} \right\rbrack\)
\emph{denote the residualized marginal covariance of interaction} \(gt\)
\emph{with the outcome, and let}
\(b_{gt} \equiv E\left\lbrack {\widetilde{z}}_{gt}\widetilde{y} \right\rbrack/E\left\lbrack {\widetilde{z}}_{gt}^{2} \right\rbrack\)\emph{,
so that} \(\left| s_{gt} \right| = c_{gt}\left| b_{gt} \right|\)\emph{.
Solve the GDD LASSO (4.3) with} \(\nu = 1\)\emph{, so that every
interaction carries weight one on the common scale, and suppose the
largest} \(\left| b_{gt} \right|\) \emph{is attained by a single
interaction cell} \(g^{*}t^{*}\)\emph{. Then}

\[\tau_{g^{*}t^{*}} = \max_{gt\in \mathcal{I}}\left| b_{gt} \right|\quad\quad\text{and}\quad\quad\tau_{gt} < \tau_{g^{*}t^{*}}\ \text{ for every }gt \neq g^{*}t^{*}. \tag{4.8}\]

\emph{The interaction that survives the largest common penalty is the
one whose coefficient} \(b_{gt}\) \emph{is largest in absolute value.}

The reason lies at the high-penalty end of the path, where every
coefficient is still zero. There each interaction faces the outcome
alone, exactly as in its short regression. Moving its coefficient a
little away from zero improves the fit at a rate equal to the magnitude
\(\left| s_{gt} \right|\) of its covariance with the residualized
outcome and costs penalty at the rate \(\alpha c_{gt}\), so the move
first pays at
\(\alpha = \left| s_{gt} \right|/c_{gt} = \left| b_{gt} \right|\), the
magnitude of its short-regression coefficient. The interaction with the
largest \(\left| b_{gt} \right|\) therefore enters first, and its
hitting time equals that coefficient exactly, not merely in rank. Until
a second interaction enters, the path of the first entrant is
\(sign\left( b_{gt} \right)\left( \left| b_{gt} \right| - \alpha \right)\):
the soft thresholding of Section 4.3, applied to a short-regression
coefficient rather than to a long-regression one. Below that point the
other interactions enter and the path is shaped by the whole Gram
matrix, so for them neither the value nor even the order of the hitting
times need match \(\left| b_{gt} \right|\). The proof is in Appendix
A.3.2.

\textbf{Corollary 1 (the critical handicap).} \emph{Suppose}
\(\max_{gt\in \mathcal{P}}\left| b_{gt} \right| > 0\)\emph{, and solve
the GDD LASSO (4.3), in which, on the common scale, each placebo
coefficient carries weight one and the treatment coefficient weight}
\(\nu > 0\)\emph{. Then the treatment interaction outlives every placebo
if} \(\nu < M_{H}\) \emph{and is outlived by some placebo if}
\(\nu > M_{H}\)\emph{, where}

\[M_{H} = \frac{\left| b_{22} \right|}{\max_{gt\in \mathcal{P}}\left| b_{gt} \right|}. \tag{4.9}\]

\textbf{Four short regressions.} By the FWL theorem, \(b_{gt}\) is also
the coefficient on \(Z_{gt}\) in the short regression of interaction
\(gt\), the least-squares regression of the outcome on \(W\) and that
one interaction column,

\[Y = W^{'}\beta + Z_{gt}\, b_{gt} + \text{error}.\]

In a sample, \({\widehat{M}}_{H}\) is computed as follows. Run the short
regression four times, once for each interaction, and record the
coefficient on the interaction each time. Divide the magnitude of the
treated-post coefficient by the largest of the other three magnitudes.
That number is \({\widehat{M}}_{H}\). The critical handicap is therefore
a ratio of regression coefficients, exactly as the breakdown value is;
the only difference is where the coefficients come from. \(M_{B}\) is the ratio from the four interactions in a single long regression;
\(M_{H}\) is the ratio from four short regressions.

\textbf{What each regression credits to its interaction.} The two sets
of coefficients are related by the omitted-variable identity,

\[b_{gt} = \gamma_{gt} + \sum_{g't' \neq gt}^{}\frac{E\left\lbrack {\widetilde{z}}_{gt}{\widetilde{z}}_{g't'} \right\rbrack}{E\left\lbrack {\widetilde{z}}_{gt}^{2} \right\rbrack}\,\gamma_{g't'}.\]

The long regression credits each interaction only with what it
contributes net of the others. The short regression credits each
interaction with whatever it carries of its correlated neighbors.

\hypertarget{why-the-two-multipliers-differ}{%
\subsection{4.5 Why the two multipliers
differ}\label{why-the-two-multipliers-differ}}

If every cross term in the omitted-variable identity vanished, then
\(b_{gt} = \gamma_{gt}\) for each interaction and the two multipliers
would be the same number. The cross terms vanish exactly when the
residualized interactions are mutually orthogonal, that is, when the
Gram matrix \(G\) is diagonal. This configuration never occurs.

\textbf{Proposition 3 (full rank without orthogonality).} \emph{In any
saturated design with at least two interaction cells, with} \(W\)
\emph{containing the intercept and the full set of group and period
dummies and with every cell share} \(p_{gt}\) \emph{(the probability
that an observation falls in cell} \((g,t)\)\emph{) strictly positive,
the residualized interactions} \({\widetilde{z}}_{gt}\) \emph{are
linearly independent, but they cannot all be mutually orthogonal: the
Gram matrix} \(G\) \emph{is nonsingular but never diagonal. Every entry
of its inverse is at least} \(1/p_{00}\)\emph{, where} \(p_{00}\)
\emph{is the share of the base cell} \((0,0)\)\emph{. This covers the
3-by-3, 2-by-3 and 3-by-2 designs, and every choice of reference point.}
In a sample the same holds with the cell shares* \(n_{gt}/n\) \emph{in
place of} \(p_{gt}\) \emph{and}
\(\widehat{G} = {\widetilde{\mathbf{Z}}}^{'}\widetilde{\mathbf{Z}}/n\)
\emph{in place of} \(G\)\emph{.}

Linear independence is Corollary A.1; Appendix A.3.1 proves the rest.
The reason orthogonality fails is easiest to see in a sample. By Lemma
A.1 each interaction estimate is a difference-in-differences of four
cell means,
\({\widehat{\gamma}}_{gt} = {\bar{Y}}_{gt} - {\bar{Y}}_{g0} - {\bar{Y}}_{0t} + {\bar{Y}}_{00}\),
and every one of the four uses the mean of the same base cell,
\({\bar{Y}}_{00}\). Whatever sampling error that mean carries enters all
four estimates at once, so they cannot be uncorrelated. Each contrast is
in effect a difference-in-differences of cell means,
\(\gamma_{gt} = (\bar{Y}_{gt} - \bar{Y}_{g0}) - (\bar{Y}_{0t} - \bar{Y}_{00})\) in a sample,
and two contrasts that share a cell mean have estimates that covary through it:
with homoskedastic errors of variance \(\sigma^{2}\),
\(\operatorname{Var}(\widehat{\gamma}) = (\sigma^{2}/n)\,G^{-1}\), so the closed form below is,
up to that factor, the covariance matrix of the four interaction estimates.

Appendix A.3.1 makes this exact. The inverse of the Gram matrix has the
closed form

\[\left\lbrack G^{- 1} \right\rbrack_{gt,\, g't'} = \frac{1}{p_{00}} + \frac{1\{ g = g'\}}{p_{g0}} + \frac{1\{ t = t'\}}{p_{0t}} + \frac{1\{(g,t) = (g',t')\}}{p_{gt}}.\]

Each term in the formula belongs to a cell whose mean enters both
contrasts, and contributes the reciprocal of that cell's share (of its
empirical probability, in a sample). The base cell \((0,0)\) enters
every contrast; the cell \((g,0)\) enters both when the two interactions
lie in the same group; the cell \((0,t)\) enters both when they lie in
the same period; and on the diagonal the interaction cell itself enters
both. Every entry is therefore at least \(1/p_{00}\), so the inverse
cannot be diagonal, and neither can the Gram matrix. The dependence is
created by removing the group and period effects; the raw interaction
indicators, which pick out disjoint cells, are orthogonal.

The two multipliers are therefore genuinely different functions of the
cell means. Table 1 summarizes what each is.

\begin{longtable}[]{@{}
  >{\raggedright\arraybackslash}p{(\columnwidth - 6\tabcolsep) * \real{0.1263}}
  >{\raggedright\arraybackslash}p{(\columnwidth - 6\tabcolsep) * \real{0.2560}}
  >{\raggedright\arraybackslash}p{(\columnwidth - 6\tabcolsep) * \real{0.2423}}
  >{\raggedright\arraybackslash}p{(\columnwidth - 6\tabcolsep) * \real{0.3686}}@{}}
\caption{\textbf{Table 1. The two multipliers}}\tabularnewline
\toprule\noalign{}
\begin{minipage}[b]{\linewidth}\raggedright
Multiplier
\end{minipage} & \begin{minipage}[b]{\linewidth}\raggedright
Starts as
\end{minipage} & \begin{minipage}[b]{\linewidth}\raggedright
Signal of interaction \(gt\)
\end{minipage} & \begin{minipage}[b]{\linewidth}\raggedright
And is also
\end{minipage} \\
\midrule\noalign{}
\endfirsthead
\toprule\noalign{}
\begin{minipage}[b]{\linewidth}\raggedright
Multiplier
\end{minipage} & \begin{minipage}[b]{\linewidth}\raggedright
Starts as
\end{minipage} & \begin{minipage}[b]{\linewidth}\raggedright
Signal of interaction \(gt\)
\end{minipage} & \begin{minipage}[b]{\linewidth}\raggedright
And is also
\end{minipage} \\
\midrule\noalign{}
\endhead
\bottomrule\noalign{}
\endlastfoot
\(M_{B}\), (4.2) & the breakdown value of the bound
\(\left| \gamma_{22}(0) \right| \leq M_{0}P\) & its coefficient in the long
regression, \(\left| \gamma_{gt} \right|\) & the critical handicap of
the separable LASSO problem (4.6) (Proposition 1) \\
\(M_{H}\), (4.9) & the critical handicap of the GDD LASSO (3.4) & its
coefficient in the short regression, \(\left| b_{gt} \right|\) & a ratio
of coefficients from four short regressions, with no path and no
asymmetric penalty (Corollary 1) \\
\end{longtable}

\textbf{One placebo vs.~several.} When the design supplies a single
placebo, \(\gamma_{P}\) is the single placebo coefficient. Define
\(k = \gamma_{22}/\gamma_{P}\) as the signed ratio of the two
long-regression coefficients. Then \(M_{B} = |k|\). From the
omitted-variable identity, \(M_{H}\) is derived as a function of \(k\)in
Appendix A.3.3. The function is never the identity. When the two columns
have the same size, as in a balanced design, they nevertheless agree on
whether the treatment interaction beats its placebo: \(M_{B} > 1\) if
and only if \(M_{H} > 1\). Once the design supplies several placebos,
each multiplier takes a maximum over its own set of magnitudes, the two
maxima need not be attained at the same cell, and no functional link
between the two multipliers is available. Appendix A.3.3 exhibits, in a
single balanced design, one set of estimates in which the treatment
interaction has the largest long-regression coefficient and the smallest
short-regression coefficient, and another in which
\({\widehat{M}}_{B} < 1 < {\widehat{M}}_{H}\).

\textbf{Remark 1 (how close the two multipliers are).} Return to the
omitted-variable identity of Section 4.4. Its weight on a neighboring
interaction,
\(E\left\lbrack {\widetilde{z}}_{gt}{\widetilde{z}}_{g't'} \right\rbrack/E\left\lbrack {\widetilde{z}}_{gt}^{2} \right\rbrack\),
is the coefficient from regressing one residualized interaction on
another, and in terms of the Gram matrix it is
\(G_{gt,\, g't'}/c_{gt}\). The identity therefore gives the gap between
the two sets of coefficients directly:

\[b_{gt} - \gamma_{gt} = \sum_{g't' \neq gt}^{}\frac{G_{gt,\, g't'}}{c_{gt}}\,\gamma_{g't'}.\]

In matrix form, write \(\Omega\) for the Gram matrix scaled row by row by its
diagonal, \(\Omega_{gt,\, g't'} = G_{gt,\, g't'}/c_{gt}\), so that \(\Omega\) has ones on its
diagonal. The omitted-variable identity is then \(b = \Omega\gamma\): the short-regression
coefficients are the long-regression coefficients mixed by \(\Omega\). Here
\({\widetilde{z}}_{gt}\), whose inner products make up \(G\), is the residual from regressing
the interaction dummy \(Z_{gt}\) on the constant and the four one-way (group and period)
dummies; it spreads over all nine cells. In the balanced 3-by-3 design it equals
\(4/9\) in its own cell, \(-2/9\) in the four cells that share its group or its period, and
\(1/9\) in the other four, and \(\Omega\) is the correlation matrix with entries
\(1\), \(-1/2\) and \(1/4\).

Each neighbor contributes in proportion to how strongly its column
overlaps with that of \(gt\), so the gap vanishes when the off-diagonal
entries of \(G\) do and is small when they are small relative to the
diagonal. Exact orthogonality is a hypothetical that no design with
occupied cells attains, but the closed form of the inverse Gram matrix
shows what approaches it. In a sample, the off-diagonal entries of
\(\left( {\widetilde{\mathbf{Z}}}^{'}\widetilde{\mathbf{Z}} \right)^{- 1}\),
\(1/n_{00} + 1\{ g = g'\}/n_{g0} + 1\{ t = t'\}/n_{0t}\), come entirely
from the five reference cells in the base control group or the base
control period, whose means the four contrasts share. If those five
cells are populated much more heavily than the four interaction cells,
their means are estimated almost without error and act as a known
benchmark: the four interaction estimates become nearly uncorrelated. In
the population the same configuration, five reference cells with shares
much larger than those of the four interaction cells, makes the Gram
matrix nearly diagonal, and \(M_{H}\) approaches \(M_{B}\).

\textbf{Remark 2 (an analogy).} The two multipliers can be pictured with
sprouts and snow. Each interaction coefficient is a sprout, and its
magnitude is the height the sprout reaches. Treatment is fertilizer,
given to one sprout only. The penalty is snow: a sprout of height \(h\)
under snow of depth \(d\) shows only \(\max(h - d,\, 0)\), which is the
soft-thresholding rule. The handicap makes the snow pile up faster over the fertilized sprout, and the critical handicap is the ratio of
its height to that of the tallest unfertilized sprout. In the pots of the separable problem (4.6), the fertilized sprout is the last to be buried exactly when \(|\gamma_{22}| > \nu P\): its height exceeds \(\nu\) times the height of the tallest unfertilized sprout. The largest handicap for which this holds is \(M_{B}\). In the shared field the heights are the short-regression coefficients \(b\), and the same contest gives \(M_{H}\). Snow falls on every sprout at the same rate, except on the fertilized one, where it piles up \(\nu\) times as fast. The handicap \(\nu\) is that rate, a penalty weight rather than a bound on the hidden bias; the two meet only at the critical value, where \(M_{B}\) is read both ways. The sprouts share
the field's wind, water and sunlight, so each helps or hinders its
neighbors. Because the field is shared, a seed's own strength can be
measured only by a ledger that accounts for every neighbor, which is what the long regression does. It holds every neighbor fixed, the ceteris paribus comparison of the Frisch--Waugh--Lovell theorem, so what remains is the seed itself, as if it grew in a pot of its own. The strength of a sprout's own seed is
its partial effect, the long-regression coefficient; the height it
reaches in the field, with its neighbors' help and hindrance included,
is its total effect, the short-regression coefficient. Entering one
sprout at a time, as each short regression does, credits its neighbors'
help and hindrance to its own seed; this is the omitted-variable bias that the short-regression coefficient carries. A neighbor that shelters a sprout from the wind makes its seed look stronger than it is; one that takes its water makes it look weaker. The contest run on the
heights in the field gives \(M_{H}\), and the contest run on the seeds'
own strength gives \(M_{B}\). How strongly two sprouts help or hinder
each other is an off-diagonal entry of \(G\). Setting these entries to
zero moves every sprout to a pot of its own, where no sprout helps or
hinders another; this is the separable problem (4.6).

\hypertarget{gdd-across-designs-one-direction-both-directions-and-collapsing}{%
\section{5. GDD across Designs: One Direction, Both Directions, and
Collapsing}\label{gdd-across-designs-one-direction-both-directions-and-collapsing}}

Section 4 worked in the 3-by-3 design, whose three placebos lie on the
time axis, on the group axis and at their corner, but nothing in either
multiplier depends on where the placebos lie or how many there are. The
same construction applies to whatever placebo cells a design supplies:
one pre-treatment placebo in the 2-by-3 design of Honest DiD, one group
placebo in the 3-by-2 design, three in the 3-by-3 design, and more in
the larger designs. Section 5.1 explains why one restriction covers all
of these designs, Section 5.2 treats the 3-by-2 design, Section 5.3 the
3-by-3 design and what is lost when a design is collapsed, and Section
5.4 compares the designs in a single table by the placebo evidence each
supplies. The results are stated for identified sets, that is, for
\(M_{B}\); they carry over to \(M_{H}\) unchanged, because Corollary 1
holds for any set of placebo cells, except where Section 5.3 notes
otherwise.

\hypertarget{one-restriction-for-every-design}{%
\subsection{5.1 One restriction for every
design}\label{one-restriction-for-every-design}}

Assumption MP bounds the hidden untreated interaction by \(M_{0}\) times
\(P\), the largest placebo interaction the design supplies. Its form is
the same in every design; what changes from one design to another is
only the set of placebo cells over which the maximum is taken. In the
2-by-3 design that set is the single time placebo, so
\(P = \left| \gamma_{21} \right|\); in the 3-by-2 design it is the
single group placebo, so \(P = \left| \gamma_{12} \right|\); in the
3-by-3 design it holds all three placebos. Every result of Section 4
applies to any design once \(P\) is read as that design's placebo set.

Two features make a single restriction on the largest placebo magnitude,
rather than one restriction for each direction or for each placebo, the
natural choice. First, it uses all the placebo evidence the design
supplies, so the researcher does not choose which placebo the treatment
interaction is compared with: the benchmark is fixed by the design, not
picked after looking at the estimates. Second, it compares interactions
that are directly comparable: each \(\gamma_{gt}\) in (3.1) is a
two-by-two difference-in-differences against the same base cell
\((0,0)\), so the treatment interaction and every placebo interaction
measure the same kind of departure from additivity, on the same outcome
scale.

\hypertarget{honesty-from-a-placebo-control-group-the-3-by-2-design}{%
\subsection{5.2 Honesty from a placebo control group: the 3-by-2
design}\label{honesty-from-a-placebo-control-group-the-3-by-2-design}}

It is the 2-by-3 design with the roles of time and group exchanged, so
everything in Section 4 carries over with \(\gamma_{12}\) in place of
\(\gamma_{21}\): the breakdown value is (4.2) with
\(P = \left| \gamma_{12} \right|\), and Proposition 1 holds as stated.

What the 3-by-2 design adds is practical. Many designs cannot supply a
second pre-treatment period --- a survey with only two waves, one before
and one after treatment, cannot --- but can still supply a second
comparison group; the Card and Krueger (1994) data used in the companion
paper are of this kind (Ryu, 2026b). A pre-treatment placebo addresses
the worry that treated and comparison units were already diverging. The
group placebo disciplines a different doubt. It addresses the worry that
the comparison group is not internally homogeneous, so that the trend
attributed to ``the controls'' depends on which controls were used.
Pre-trend inspection through the 2-by-3 design (Honest DiD) cannot
detect this second problem.

\hypertarget{honesty-in-both-directions-and-the-cost-of-collapsing}{%
\subsection{5.3 Honesty in both directions, and the cost of
collapsing}\label{honesty-in-both-directions-and-the-cost-of-collapsing}}

The 3-by-3 design supplies three placebos, and everything in Section 4
applies with the maximum in the denominator taken over all three. One
feature of the one-placebo case does not survive: the maximum operator
breaks the closed-form link between \(M_{B}\) and \(M_{H}\).

The two-direction design also shows what is lost by not using it. A
researcher whose data would support it may instead pool untreated groups
into fewer controls, or pre-treatment periods into fewer control
periods. Such a collapse happens when the data are organized, before
anything is estimated: the collapsed design has its own saturated
regression and its own placebos, which are new quantities rather than a
subset of the full design's. Whether it pools groups or periods, what a
collapse does to the multiplier, in the analysis and in the numbers
alike, turns on one question: does it keep the base cell, the cell
against which every interaction of the design is measured? We set out
the framework first and then take the two cases in turn. Collapses that
keep the base cell come first. They are the cleaner case in theory,
since they yield exact results, and the more useful one in practice,
since the base control group and the base control period are the nearest
comparisons, and what a researcher typically pools are the more distant
groups and the earlier periods. At the other extreme, pooling every
untreated group into one control and every pre-treatment period into one
leaves the canonical 2-by-2 design, which has no placebo at all;
inference then has to take parallel trends as an assumption. This is the
limiting case of a collapse that absorbs the base cell, and Proposition
5 covers it.

\textbf{Collapsing.} Consider a design that extends the 3-by-3 design
along either axis or both. Groups are indexed \(g = 0,1,\ldots,R\) and
periods \(t = 0,1,\ldots,C\), with \(R,C \geq 2\), so that the design
has \(R + 1\) groups and \(C + 1\) periods; the 3-by-3 design is the
case \(R = C = 2\). As in Section 3.1, group \(0\) is the base control
group and period \(0\) the base control period, so that \((0,0)\) is the
base cell from which every interaction is measured. Group \(R\) is the
treated group and period \(C\) the post-treatment period, so that
\((R,C)\) is the treated cell. The groups \(1,\ldots,R - 1\) are further
untreated groups and the periods \(1,\ldots,C - 1\) further
pre-treatment periods. The interactions \(\gamma_{gt}\), \(g,t \geq 1\),
are defined by (3.1); the treatment interaction is \(\gamma_{RC}\), the
other \(RC - 1\) interactions are placebos, and \(P\) is the largest
placebo magnitude.

A collapse divides the untreated groups, the pre-treatment periods, or
both into blocks. A block \(B\) of groups has cell means
\(\mu_{Bt} = \sum_{g \in B}^{}v_{g}\mu_{gt}\), with weights
\(v_{g} \geq 0\) that sum to one and are assumed to be the same in every
period; a block \(J\) of periods has cell means
\(\mu_{gJ} = \sum_{t \in J}^{}u_{t}\mu_{gt}\), with weights
\(u_{t} \geq 0\) that sum to one and are assumed to be the same in every
group. The treated group and the post-treatment period are never pooled,
so the treated cell \((R,C)\) is a cell of every collapsed design; a
group or period left unpooled is a block of its own with weight one. A
collapse \emph{keeps the base cell} when the base control group and the
base control period are each a block of their own, so that \((0,0)\) is
the base cell of the collapsed design as well. It \emph{absorbs the base
cell} when it pools the base control group with another group or the
base control period with another period, so that the collapsed design's
base cell mixes \((0,0)\) with other cells. Keeping the base cell and
the treatment cell while pooling something requires \(R \geq 3\) or
\(C \geq 3\): in the 3-by-3 design, where the treated group and the
post-treatment period are never pooled, every collapse absorbs the base
cell.

\textbf{Collapsing that keeps the base cell.} The collapsed design then
measures every interaction from the same base cell as the full design.

\textbf{Proposition 4 (collapsing that keeps the base cell).} \emph{In a
design of this kind with} \(P > 0\) \emph{and}
\(\gamma_{RC} \neq 0\)\emph{, apply a collapse that keeps the base
cell.}

\emph{(a) What the collapsed design estimates. Every interaction of the
collapsed design is a weighted average of interactions of the full
design,}

\[\gamma_{BJ}^{\,\text{pool}} = \sum_{g \in B}^{}{\sum_{t \in J}^{}v_{g}}u_{t}\,\gamma_{gt}. \tag{5.1}\]

\emph{In particular the treatment interaction is unchanged,}
\(\gamma_{RC}^{\,\text{pool}} = \gamma_{RC}\)\emph{, and every placebo
of the collapsed design is a weighted average of placebos of the full
design.}

\emph{(b) The multiplier can only be overstated. The collapsed design's
largest placebo magnitude satisfies} \(P^{\,\text{pool}} \leq P\)\emph{,
so}

\[M_{B}^{\,\text{pool}} = \frac{\left| \gamma_{RC} \right|}{P^{\,\text{pool}}} \geq M_{B},\]

\emph{with equality if and only if some placebo of the collapsed design
averages, with positive weight, only placebos of the full design that
have magnitude} \(P\) \emph{and a common sign. The ratio}
\(M_{B}^{\,\text{pool}}/M_{B} = P/P^{\,\text{pool}}\) \emph{has no upper
bound, and if} \(P^{\,\text{pool}} = 0\) \emph{the collapsed multiplier
is infinite.}

\emph{(c) The same holds for the estimates. Without covariates the
estimates are the corresponding contrasts of sample cell means, by Lemma
A.1, and pooling the data weights each pooled cell by its count. If each
pooled group's share of its block's observations is the same in every
period, and each pooled period's share the same in every group, as in a
balanced panel, (a) and (b) hold for the estimates, and}
\({\widehat{M}}_{B}^{\,\text{pool}} \geq {\widehat{M}}_{B}\) \emph{in
every sample.}

The proof is in Appendix A.4. Part (a) is the algebra of weighted
averages of cell means, and it needs the pooling weights to stay fixed
across the cells being pooled. When untreated groups are pooled, each
group in a block must carry the same weight \(v_{g}\) in every period,
so that the pooled group has the same composition before and after
treatment; otherwise a shift in its composition would be read as a
change in its outcome. When pre-treatment periods are pooled, each
period in a block must carry the same weight \(u_{t}\) in every group,
so that the pooled period is the same mixture of periods for the treated
group and for every control group; otherwise a difference in how the
periods are mixed would be read as a difference between groups. Part (b)
follows because an average of numbers is never larger in magnitude than
the largest of them, while the numerator is untouched: keeping the base
cell keeps the treatment interaction exactly as it was, and pooling can
then only blur the placebo evidence, never sharpen it. Placebos of
different signs inside a block cancel, and the collapsed design can look
arbitrarily robust. Section 6.2 draws the consequence for inference:
whenever the collapse inflates the multiplier, even the lower confidence
bound of the collapsed design ends up above the full design's multiplier
as the sample grows. Neither Proposition 4 nor Corollary 2 has a
counterpart for \(M_{H}\), because a collapse changes the Gram matrix
itself.

\textbf{Collapsing that absorbs the base cell.} In a collapse of this
kind the base control group is pooled with other untreated groups, or
the base control period with other pre-treatment periods, so that the
collapsed design measures its interactions from a mixture of \((0,0)\)
with other cells rather than from \((0,0)\) itself. Both pieces of the
argument behind Proposition 4 then fail: the treatment interaction no
longer passes through unchanged, and the collapsed placebos are no
longer averages of the full design's placebos. In the 3-by-3 design,
every collapse is of this kind. Its special case pools both axes at once
and absorbs the base cell entirely, leaving the canonical 2-by-2 design.

\textbf{Proposition 5 (collapsing the 3-by-3 design).} \emph{Let the
3-by-3 design be organized instead as a collapsed design and represented
by its own saturated regression, with pooling weights as defined above.}

\emph{(a) Pooling the two untreated groups into a single control that
gives weight} \(w \in (0,1)\) \emph{to the placebo control group
produces a 2-by-3 design whose two interactions are}

\[\gamma_{2t}^{\,\text{pool}} = \gamma_{2t} - w\,\gamma_{1t},\quad\quad t = 1,2. \tag{5.2}\]

\emph{Pooling the two pre-treatment periods into one that gives weight}
\(v \in (0,1)\) \emph{to the far pre-period produces a 3-by-2 design
whose two interactions are}
\(\gamma_{g2}^{\,\text{pool}} = \gamma_{g2} - v\,\gamma_{g1}\)
\emph{for} \(g = 1,2\)\emph{. Each is displaced by a multiple of an
interaction the collapse has removed, and the collapsed multiplier is
the ratio of the two interaction magnitudes.} \emph{Pooling both, the
groups with weight} \(w\) \emph{and the periods with weight}
\(v\)\emph{, produces the canonical 2-by-2 design, whose single
interaction is}
\(\gamma_{22}^{\,\text{pool}} = \gamma_{22} - w\gamma_{12} - v\gamma_{21} + wv\gamma_{11}\)
\emph{and which has no placebo left.}

\emph{(b) Pooling the two untreated groups leaves the multiplier
unchanged when the two interactions it removes,} \(\gamma_{11}\)
\emph{and} \(\gamma_{12}\)\emph{, are both zero; pooling the two
pre-treatment periods leaves it unchanged when} \(\gamma_{11}\)
\emph{and} \(\gamma_{21}\) \emph{are both zero.} \emph{Pooling both
leaves the treatment interaction unchanged when all three placebos are
zero, but the 2-by-2 design it produces has no placebo with which to
show this: its multiplier is not defined, and the sign of the treatment
effect can be read from it only under exact parallel trends.}

(c) If the group collapse is applied and \(\gamma_{22}\) \emph{shares the sign of} \(- \gamma_{12}\), so that the untreated change keeps the same direction along the group ordering, the numerator rises: \(\left| \gamma_{22}^{\,\text{pool}} \right| = \left| \gamma_{22} \right| + w\left| \gamma_{12} \right|\). If the period collapse is applied and \(\gamma_{22}\) \emph{shares the sign of} \(- \gamma_{21}\)\emph{, so that the change keeps the same direction along the calendar, the numerator rises:} \(\left| \gamma_{22}^{\,\text{pool}} \right| = \left| \gamma_{22} \right| + v\left| \gamma_{21} \right|\)\emph{.}

The proof is in Appendix A.4. Part (b) says when collapsing is innocent.
The interactions a group collapse removes are the placebo control
group's departures from the base control group. If they are zero, the
two comparison groups were alike to begin with, and splitting them
bought nothing, and merging them lost nothing. If they are not, the two
groups are heterogeneous, and pooling them into one control hides
exactly the heterogeneity the 3-by-3 design was built to reveal; the
same holds for a collapse of the two pre-treatment periods. Part (c) is
the case Section 4.1 singled out. That \(\gamma_{22}\) shares the sign
of \(- \gamma_{21}\) means that the untreated change keeps the same
direction along the calendar, with no reversal at the base control
period. Diluting the base period with an earlier one then adds a share
\(v\) of that drift, an untreated quantity, to the treatment
interaction,
\(\gamma_{22}^{\,\text{pool}} = \theta + \gamma_{22}(0) - v\gamma_{21}\).
The added term has the sign of \(\gamma_{22}(0)\), and hence of
\(\gamma_{22} = \theta + \gamma_{22}(0)\) when the treatment effect does
not reverse that sign, so the observable treatment interaction grows in
magnitude while the unobservable treatment effect stays the same: the
coefficient now confounds the treatment effect with more of the pre-treatment trend. Pooling the placebo control group into the base likewise adds a share \(w\) of the untreated difference along the group ordering, \(-w\gamma_{12}\), to the treatment interaction.

Only in the case of part (b) does the comparison settle exactly, and
(5.2) shows why. When the interactions a group collapse removes are
zero, the placebo control group moves exactly as the base control group
does, so pooling the two leaves the base where it was: the treatment
interaction is unchanged, and the single collapsed placebo is
\(\gamma_{21}\), which is then also the largest placebo of the full
design, since the other two, \(\gamma_{11}\) and \(\gamma_{12}\), are
zero. Away from that case both parts of the ratio move, and neither
moves in a fixed direction. The numerator moves because the treatment
interaction is now measured from a pooled base, which displaces it by
\(- w\gamma_{12}\), a multiple of a removed interaction that may have
either sign. The denominator moves because the collapsed placebo,
\(\gamma_{21} - w\gamma_{11}\), is a difference rather than an average
of the full design's placebos, and it may fall below \(P\) or exceed it.
No inequality between the two multipliers can therefore hold in general.
The decomposition

\[\frac{M_{B}^{\,\text{pool}}}{M_{B}} = \underset{\text{displacement of the numerator}}{\underbrace{\frac{\left| \gamma_{22} - w\gamma_{12} \right|}{\left| \gamma_{22} \right|}}} \times \underset{\text{a maximum against a single displaced interaction}}{\underbrace{\frac{\max\left\{ \left| \gamma_{11} \right|,\left| \gamma_{12} \right|,\left| \gamma_{21} \right| \right\}}{\left| \gamma_{21} - w\gamma_{11} \right|}}}\]

shows how the two movements combine for the group collapse; the period
collapse is the same with groups and periods exchanged and \(v\) in
place of \(w\). As the treatment signal grows the first factor tends to
one, and the comparison is decided by the second, a maximum over three
placebos against a single displaced one.

A direction emerges under one ordering. Suppose that, after treatment,
the untreated change keeps the same direction along the group ordering,
from the placebo control group through the base control group to the
treated group, with no reversal at the base control group, so that the
base control group's change lies between the other two; if the treatment
effect does not reverse the sign of the untreated interaction,
\(\gamma_{22}\) then shares the sign of \(- \gamma_{12}\). Then the
first factor exceeds one, since by part (c) the numerator becomes
\(\left| \gamma_{22} \right| + w\left| \gamma_{12} \right|\), and the
multiplier can fall only if the single collapsed placebo exceeds the
largest of the full design's three placebos by more than that factor.
This can happen, but it is the less common case: in the simulations of
the companion paper (Ryu, 2026b), either collapse of the 3-by-3 design
makes the multiplier spuriously larger in about 85 percent of randomly
drawn designs. Collapsing that absorbs the base cell thus tends to
inflate the multiplier artificially, though not with the certainty that
Proposition 4 establishes when the base cell is kept.

\textbf{The limiting collapse: the 2-by-2 design.} Pooling both axes of
the 3-by-3 design removes all three placebos. With the groups pooled
with weight \(w\) and the periods with weight \(v\), the single
interaction of the collapsed design is

\[\gamma_{22}^{\,\text{pool}} = \gamma_{22} - w\gamma_{12} - v\gamma_{21} + wv\gamma_{11} = \theta + \left( \gamma_{22}(0) - w\gamma_{12} - v\gamma_{21} + wv\gamma_{11} \right),\]

so the 2-by-2 contrast reads the treatment effect with a bias equal to
the term in parentheses. The bias is a polynomial in the pooling
weights, and it vanishes for every choice of \(v\) and \(w\) only if
each of its coefficients is zero: \(\gamma_{22}(0) = 0\) and
\(\gamma_{11} = \gamma_{12} = \gamma_{21} = 0\). Whatever groups and
periods have been pooled into it, the 2-by-2 design is therefore valid
only when parallel trends hold exactly throughout the 3-by-3 design,
among the untreated cells as well as in the treated cell, and it has no
placebo with which to check any of this. Assumption MP then has no
placebo to bound the hidden interaction by: its maximum is taken over an
empty set, the multiplier is not defined, and the only restriction left
that delivers the sign of the treatment effect is exact parallel trends,
\(\gamma_{22}(0) = 0\). Taking the largest magnitude over an empty set
to be zero, as in the case \(P^{\,\text{pool}} = 0\) of Proposition
4(b), makes the multiplier infinite: the 2-by-2 design claims robustness
at every multiplier. Imposing parallel trends without honesty is thus
the limiting case of collapsing, and the most overconfident one:
whatever the full design would have displayed is pooled away before it
can be seen, and what remains is the opposite of honest practice.

\textbf{Remark 3 (why collapsing tends to overstate robustness).} The
confidence a collapsed design reports comes not from a stronger
treatment signal but from reading the placebo evidence more coarsely
than the data allow. When the base cell is kept, Proposition 4 makes
this exact. When it is absorbed, it remains a tendency. The remedy is
simple: when the data support the full design, report it.

\hypertarget{what-the-framework-generalizes}{%
\subsection{5.4 What the framework
generalizes}\label{what-the-framework-generalizes}}

The organizing variable is how much internal placebo evidence a design
supplies, and Table 2 sets out the classification.

\begin{longtable}[]{@{}
  >{\raggedright\arraybackslash}p{(\columnwidth - 6\tabcolsep) * \real{0.1042}}
  >{\raggedright\arraybackslash}p{(\columnwidth - 6\tabcolsep) * \real{0.1719}}
  >{\raggedright\arraybackslash}p{(\columnwidth - 6\tabcolsep) * \real{0.4948}}
  >{\raggedright\arraybackslash}p{(\columnwidth - 6\tabcolsep) * \real{0.2188}}@{}}
\caption{\textbf{Table 2. Designs, the placebo evidence they supply, and
the honesty each supports}}\tabularnewline
\toprule\noalign{}
\begin{minipage}[b]{\linewidth}\raggedright
Design
\end{minipage} & \begin{minipage}[b]{\linewidth}\raggedright
Internal placebo evidence
\end{minipage} & \begin{minipage}[b]{\linewidth}\raggedright
Largest placebo \(P\)
\end{minipage} & \begin{minipage}[b]{\linewidth}\raggedright
Honesty supported
\end{minipage} \\
\midrule\noalign{}
\endfirsthead
\toprule\noalign{}
\begin{minipage}[b]{\linewidth}\raggedright
Design
\end{minipage} & \begin{minipage}[b]{\linewidth}\raggedright
Internal placebo evidence
\end{minipage} & \begin{minipage}[b]{\linewidth}\raggedright
Largest placebo \(P\)
\end{minipage} & \begin{minipage}[b]{\linewidth}\raggedright
Honesty supported
\end{minipage} \\
\midrule\noalign{}
\endhead
\bottomrule\noalign{}
\endlastfoot
2-by-2, canonical & none & --- & none; parallel trends must be
imposed \\
2-by-3 & one extra pre-treatment period & \(\left| \gamma_{21} \right|\)
& temporal; Honest DiD, (4.2) \\
3-by-2 & one extra comparison group & \(\left| \gamma_{12} \right|\) &
cross-group, (4.2) \\
3-by-3 & both &
\(\max\{\left| \gamma_{11} \right|,\left| \gamma_{12} \right|,\left| \gamma_{21} \right|\}\)
& temporal and cross-group jointly, (4.2) \\
\end{longtable}

The canonical two-group, two-period design supports no honesty analysis:
with a single interaction there is no placebo, and a multiplier would
have to be imported from outside the data; it is also what the extreme
collapse of Section 5.3 leaves. The other rows are the designs treated
in Sections 4 and 5.

\textbf{When the base control group is not obvious.} The two axes differ
in how the base is chosen. Time comes with a natural order: the base
control period is simply the pre-treatment period closest to treatment,
and choosing it involves no judgment at all. Groups usually come with no
such order. Which untreated group is nearer the treated one, in
geography, in composition or in whatever dimension the application makes
salient, is a substantive judgment, and in many applications the answer
is not clear. When it is not, both assignments can be estimated from the
same nine cells. The smaller lower confidence bound is the one to
report: a claim that survives it survives either assignment. We call
this the \emph{adverse reading}. It removes the one discretionary choice
that the group axis brings into the design. Switching the base control
group moves every interaction by a placebo. In the 3-by-2 design the
treatment interaction becomes \(\gamma_{22} - \gamma_{12}\) and the
group placebo \(- \gamma_{12}\), so the two codings report \(|x - 1|\)
and \(|x|\), with \(x = \gamma_{22}/\gamma_{12}\), exactly as the two
choices of base period do in Section 4.1. The same reading applies
whenever the construction of a comparison group involves a judgment of
this kind.

\hypertarget{the-multipliers-as-estimands-and-inference-on-them}{%
\section{6. The Multipliers as Estimands, and Inference on
Them}\label{the-multipliers-as-estimands-and-inference-on-them}}

Sections 4 and 5 produced two numbers and established what they mean.
This section asks what kind of objects they are and how a researcher
should report them. The answer changes the practice of sensitivity
analysis, and it is the reason the paper insists on estimating the
multiplier rather than reporting it as a threshold. Section 6.1 states
the estimands; Section 6.2 gives a lower confidence bound for them.

\hypertarget{the-two-multipliers-as-estimands}{%
\subsection{6.1 The two multipliers as
estimands}\label{the-two-multipliers-as-estimands}}

Both multipliers are ratios of a treatment signal to the largest placebo
signal:

\[M_{B} = \frac{\left| \gamma_{22} \right|}{\max_{gt\in \mathcal{P}}\left| \gamma_{gt} \right|},\quad\quad\quad M_{H} = \frac{\left| b_{22} \right|}{\max_{gt\in \mathcal{P}}\left| b_{gt} \right|},\]

the first built from the coefficients of the long regression of the
residualized outcome on all the residualized interactions, the second
from the coefficients of the short regressions on one interaction at a
time. Both ratios compare coefficients measured in the units of the
outcome, so neither requires rescaling.

Provided the largest placebo signal is nonzero, both ratios are
functions of moments of observable variables and are therefore point
identified. For \(M_{B}\) the point is worth stating, since it first
appeared in Section 4.1 as a breakdown value, an object usually
discussed within partial identification. The rest of this section works
with \(M_{B}\), because it is the multiplier that carries an
identification statement; the same construction applied to the
short-regression coefficients gives a bound for \(M_{H}\).

\textbf{What this changes, and what it does not.} For a fixed multiple
\(M_{0}\) the treatment effect remains partially identified: Assumption MP
leaves the interval \(\Theta(M_{0})\) of (4.1), and nothing in the data
narrows it. What changes is the object reported. Rather than an interval
for \(\theta\) at each \(M_{0}\), or a breakdown value computed from the
sample and reported as if it were the parameter itself, we treat
\(M_{B}\) as the estimand. \(M_{B}\) is a population parameter and
carries no sampling uncertainty; its estimate \({\widehat{M}}_{B}\)
does, and it is the estimate whose precision has to be stated. We
therefore report \({\widehat{M}}_{B}\) together with a lower confidence
bound for \(M_{B}\), which reflects that precision. A breakdown value of
2.5 estimated in a 3-by-3 design with 40 independent observations in
each cell and one estimated with a hundred times as many, 4,000 in each
cell, are not the same evidence: the interaction estimates of the second
have standard errors a tenth as large. Treating the multiplier as an
estimand makes this difference visible, and the lower bound is how it
shows: a design with \({\widehat{M}}_{B} = 2.5\) and
\({\widehat{M}}_{B}^{L} = 1.4\) supports a claim of robustness up to a
bias in the treatment cell of 1.4 times the largest placebo interaction,
while one with the same \({\widehat{M}}_{B}\) but
\({\widehat{M}}_{B}^{L} = 0.4\) supports no such claim.

A lower confidence bound for \(M_{B}\) translates directly back into an
identification statement. If \({\widehat{M}}_{B}^{L}\) satisfies
\(\Pr\{ M_{B} \geq {\widehat{M}}_{B}^{L}\} \geq 1 - \xi\), where
\(\xi \in (0,1)\) is the error probability chosen by the researcher,
then with probability at least \(1 - \xi\) the sign of \(\theta\) is identified under
Assumption MP for every multiple \(M_{0} < {\widehat{M}}_{B}^{L}\) simultaneously. In words:
if the multiple \(M_{0}\) fixed in advance lies below the lower bound, the sign of the
treatment effect, in the direction claimed in advance, is confirmed with confidence at least \(1 - \xi\), 95 percent when \(\xi = 0.05\). Equivalently, the probability of declaring the sign confirmed when in fact \(M_{0} \geq M_{B}\) is at most \(\xi\). The
lower confidence bound is the honest version of the breakdown value
itself: it is the robustness the design can support once sampling
uncertainty is taken into account. Reporting \({\widehat{M}}_{B}^{L}\)
alongside \({\widehat{M}}_{B}\) is therefore more informative than
reporting a point estimate of the breakdown value alone, and it is the
practice this paper advocates. A bound of zero should be reported
together with its reason: when the sign of the effect is not certified
even at \(M_{0} = 0\), the result is fragile in the strongest sense.

\hypertarget{a-lower-confidence-bound-for-the-multiplier}{%
\subsection{6.2 A lower confidence bound for the
multiplier}\label{a-lower-confidence-bound-for-the-multiplier}}

The obstacle is not that \(M_{B}\) is hard to estimate but that it is
not everywhere a differentiable function of the interaction parameters,
and it fails to be so in two separate ways. The absolute value in the
numerator creates a kink at \(\gamma_{22} = 0\). The maximum in the
denominator, taken over placebo magnitudes, creates a kink wherever the
two or three largest magnitudes are equal, including two placebos of
equal magnitude and different signs, even when the treatment interaction
and every placebo coefficient are far from zero. Away from these points
the ratio is smooth; with a single placebo, as in the 2-by-3 or the
3-by-2 design, only the kink at \(\gamma_{22} = 0\) remains. At a kink
the bootstrap distribution does not converge to the sampling
distribution of the estimator, so the bootstrapped percentile interval
has no coverage guarantee, and the failure is not repaired by taking
more bootstrap replications (Fang and Santos, 2019). Close to a kink the
bootstrap is unreliable as well, and how close the true parameters lie
to a kink is not known. The bootstrap of the ratio is therefore not a
reliable basis for a lower bound on \(M_{B}\), and the bound constructed
below does not rest on it. The maximum over placebo magnitudes is an
intersection bound in the sense of Chernozhukov et al.~(2013). Its plug-in
estimate is biased upward, so the point estimate of the ratio is biased
downward. The lower bound avoids this: it never estimates the maximum,
but tests each placebo separately with its own standard error.

For robustness, what matters is a lower confidence bound for \(M_{B}\),
how large the multiplier is at least. We therefore construct a one-sided
confidence interval \(\lbrack{\widehat{M}}_{B}^{L},\infty)\) with
coverage \(1 - \xi\). Because the whole error probability is spent on
the lower side, \({\widehat{M}}_{B}^{L}\) lies above the lower end of
the equal-tailed two-sided interval built from the same statistics. The
construction thus narrows the options in three steps: it reports a lower
bound only, because that is the question robustness asks; it sets aside
the bootstrap of the ratio, which fails at the kinks, and joint
confidence regions, which are two-sided by construction (see the end of
this section); and it inverts one-sided tests of linear inequalities,
whose critical values may be taken either from the normal distribution
or from a cluster bootstrap.

\textbf{The procedure in outline.} Set in advance the sign \(s\) that
the study claims for the treatment effect. At each candidate value
\(M_{0}\) of the assumed multiple, run six one-sided \(t\)-tests, one for each inequality below; if
all six reject, \(M_{0}\) is certified, meaning that with the stated
confidence the sign of \(\theta\) is identified at \(M_{0}\). Start at
\(M_{0} = 0\) and raise \(M_{0}\). At small \(M_{0}\), normally including \(M_{0} = 0\),
all six tests reject; as \(M_{0}\) rises the placebo terms grow, and sooner
or later one test fails to reject. The exception is a test that fails to
reject already at \(M_{0} = 0\). There the six inequalities coincide in
\(s\gamma_{22} > 0\), so this happens when the treatment interaction
itself is not significant in the direction \(s\): even under exact
parallel trends the data give no statistically significant evidence on
the sign of the treatment effect. The first \(M_{0}\) at which some test
fails to reject is the lower bound \({\widehat{M}}_{B}^{L}\). This is
what inverting the tests means: the test is run at every \(M_{0}\), and the
bound collects the values it certifies.

\textbf{The hypothesis tested at each multiplier.} The construction
inverts tests, one for each candidate value \(M_{0} \geq 0\) of the
assumed multiple of Assumption MP. At a candidate
\(M_{0}\) the null hypothesis is that robustness in the direction \(s\)
fails there: under Assumption MP with multiple \(M_{0}\) the identified
set (4.1) is not contained in the side of zero that \(s\) indicates,
which is the case whenever \(M_{B} \leq M_{0}\). Rejecting it is the good
news: it certifies that the sign of \(\theta\) is identified at \(M_{0}\)
and equals \(s\). Failing to reject means that the data do not certify
it. Why state the null this way round? Two reasons point the same way.
First, as is usual, the claim the researcher wants to establish, that
the sign of \(\theta\) is identified, is placed in the alternative, so
that it is asserted only when the data reject its negation. Second, with
the null oriented this way the claim is an intersection of six
inequalities, so the combined test rejects the null only when all six
tests do, and its size is at most \(\xi\) without adjustment.

\textbf{Six linear inequalities.} The claim to be certified, the
alternative hypothesis, is that \(s\gamma_{22} > M_{0}|\gamma_{P}|\) for
every placebo \(P\). The claim is directional: \(s\gamma_{22}\) is the
treatment interaction measured in the direction the study claims. When
its estimate points in that direction, \(s\hat{\gamma}_{22}\) is
positive and the tests have something to certify. When it points the
other way, \(s\hat{\gamma}_{22}\) is negative, every one-sided test
fails to reject already at \(M_{0} = 0\), and the bound is zero, the case
noted above: even under exact parallel trends the data do not support
the claimed sign. Two further steps turn the claim into linear
inequalities. Taking the placebos one at a time removes the maximum over
them. And since \(|\gamma_{P}|\) is the larger of \(\gamma_{P}\) and
\(-\gamma_{P}\), the claim must hold in both directions of each placebo,
\(s\gamma_{22} - M_{0}\gamma_{P} > 0\) and
\(s\gamma_{22} + M_{0}\gamma_{P} > 0\), whatever the placebo's own value. At
a given \(M_{0}\) each inequality concerns a fixed linear combination of the
estimates and is checked by a standard one-sided \(t\)-test. The 3-by-3
design has three placebos and hence six inequalities; number them
\(k = 1, \ldots, 6\).

In the population only one inequality of each pair binds, the one in
which the placebo enters with its own sign. Both are nevertheless
tested. The placebo's direction is estimated, not known, and the two
inequalities have different standard errors, so when the placebo
estimate is small relative to its precision, or correlated with the
treatment estimate, the inequality that binds at the estimates need not
be the first to fail. Testing both avoids choosing between them on the
basis of the data, a choice that could only make rejection easier.
In practice the three inequalities in which each placebo works against
the claimed effect at its estimated sign usually decide the bound. The
other three matter when a placebo estimate is close to zero. Its sign is
then uncertain, and only by testing both signs does the bound keep its
coverage; dropping them can only raise the bound. In the audit of Ryu
(2026b), testing only the three would change the bound in one design of
thirty-two, early abortion legalization under the non-southern coding,
where the binding placebo estimate is close to zero (\(t = - 0.19\)):
0.58 instead of 0.37.

\textbf{Two levels of hypotheses.} For the \(k\)-th inequality alone,
the alternative \(H_{1}^{(k)}\) is that the \(k\)-th linear combination
is positive, and the null \(H_{0}^{(k)}\) is that it is not, so that the
inequality fails. For the first inequality of a pair, for example, we
test \(H_{0}^{(k)}:\ s\gamma_{22} - M_{0}\gamma_{P} = 0\) against the
one-sided \(H_{1}^{(k)}:\ s\gamma_{22} - M_{0}\gamma_{P} > 0\).\footnote{The
null is stated as an equality rather than as \(s\gamma_{22} - M_{0}\gamma_{P} \leq 0\)
because the boundary is its least favorable point. A test whose size is
\(\xi\) there has size at most \(\xi\) over the whole composite null, so
the inference is conservative. The argument is given below.} The claim to be
certified, the alternative hypothesis, is that all six inequalities
hold, \(H_{1} = \bigcap_{k}H_{1}^{(k)}\), and its complement, the null
hypothesis of the combined test, is that at least one of them fails,
\(H_{0} = \bigcup_{k}H_{0}^{(k)}\). Each inequality has its own
one-sided test at level \(\xi\), which rejects \(H_{0}^{(k)}\) when its
\(t\)-statistic exceeds \(z_{1 - \xi}\). The combined test rejects
\(H_{0}\) when all six individual tests reject, and fails to reject
\(H_{0}\) when at least one of them does not.

\textbf{Why no adjustment for the number of tests is needed.} By the
intersection--union principle (Berger, 1982; Berger and Hsu, 1996) the
size of the combined test is at most \(\xi\). The contrast with the
usual multiple-testing problem lies in the direction of the combination.
When a conclusion follows from any one rejection, chance rejections
accumulate across the tests and the level must be divided among them, as
Bonferroni does; here the rejection of the null hypothesis requires
every rejection, and requiring more rejections can only lower the
probability of a false rejection, guaranteeing the coverage. Adding tests therefore makes certification harder, not easier. No
Bonferroni split is needed: each test uses the one-sided critical value
\(z_{1 - \xi}\). Our test raises none of the difficulties of testing
inequality constraints (Wolak, 1989). Those arise when several
inequalities are tested at once by a single statistic, whose null
distribution is then a mixture of chi-squared distributions that depends
on where in the null the parameters lie. Here each statistic is a
scalar, its rejection probability under \(H_{0}^{(k)}\) is largest at
the boundary where the \(k\)-th linear combination is zero, and there it
equals \(\xi\) asymptotically; the boundary is the least favorable
point, and \(z_{1 - \xi}\) is the right critical value. To see this,
write \(c_{k}\) for the \(k\)-th linear combination, so that
\(H_{0}^{(k)}:\ c_{k} \leq 0\) against \(H_{1}^{(k)}:\ c_{k} > 0\): the
null is a weak inequality, and hence composite, while the alternative is
a strict inequality in one direction. Since
\(t_{k} = \left( {\widehat{c}}_{k} - c_{k} \right)/{\widehat{\text{se}}}_{k} + c_{k}/{\widehat{\text{se}}}_{k}\),
for every \(c_{k} \leq 0\)

\[\Pr\left\{ t_{k} > z_{1 - \xi} \right\} \leq \Pr\left\{ \left( {\widehat{c}}_{k} - c_{k} \right)/{\widehat{\text{se}}}_{k} > z_{1 - \xi} \right\} \rightarrow \xi,\]

with equality at \(c_{k} = 0\). A test whose size is \(\xi\) at the
boundary therefore has size at most \(\xi\) over the whole null. For
this reason, and in keeping with the conservative, adverse reading that
runs through the paper, we state each null, without loss of generality,
at its least favorable point, as the equality \(c_{k} = 0\) against
\(c_{k} > 0\), rather than as the inequality \(c_{k} \leq 0\); the
difficulties of a null stated as an inequality then do not arise.

\textbf{The lower bound.} The bound is the smallest \(M_{0}\) at which some
test fails to reject, that is, the point at which the certification
stops,

\[{\widehat{M}}_{B}^{L} = \inf\left\{ M_{0} \geq 0:\ t_{P}^{\pm}(M_{0}) < z_{1 - \xi}\ \text{ for some }P\in \mathcal{P}\text{ and some direction } \pm \right\},\]

\[t_{P}^{\pm}(M_{0}) = \frac{s{\widehat{\gamma}}_{22} \pm M_{0}{\widehat{\gamma}}_{P}}{\widehat{\text{se}}\left( s{\widehat{\gamma}}_{22} \pm M_{0}{\widehat{\gamma}}_{P} \right)},\]

and \(\Pr\{ M_{B} \geq {\widehat{M}}_{B}^{L}\} \geq 1 - \xi\)
asymptotically. The statement assumes that the four interaction
estimates are jointly asymptotically normal and that the clustered
variance estimator is consistent, which requires the number of clusters
to grow. The logic can be pictured as climbing from \(M_{0} = 0\) and
stopping at the first value of \(M_{0}\) at which some test fails to reject.
The bound can exceed \(M_{B}\) only if all six tests reject at
\(M_{0} = M_{B}\), where \(H_{0}\) is true, and by the argument above this
happens with probability at most \(\xi\) asymptotically; that is the
coverage statement. Equivalently, let \(m_{k}\) be the first multiple
at which the \(k\)-th test fails to reject,
\(m_{k} = \inf\{ M_{0} \geq 0:\ t_{k}(M_{0}) < z_{1 - \xi}\}\), infinite if it
never fails; then \({\widehat{M}}_{B}^{L} = \min_{k}m_{k}\), the
smallest of six critical multiples. At \(M_{0} = 0\) the six inequalities
coincide in \(s\gamma_{22} > 0\); if that single test fails, the bound
is zero. This includes the case in which the estimate has the sign
opposite to \(s\): no separate rule is needed for it. A bound of zero for this reason marks a result that is fragile
in a stronger sense than a small bound: the sign of the effect is not
certified even under exact parallel trends, so no robustness to a
failure of parallel trends can be claimed at all. The sign \(s\) is
fixed before the data are examined; choosing it after seeing them would
not keep the error probability at \(\xi\), and examining both signs of
the effect requires \(\xi/2\) for each.

\textbf{Corollary 2 (the lower bound of a collapsed design).} \emph{Take
a collapse that keeps the base cell and inflates the multiplier,}
\(M_{B}^{\,\text{pool}} > M_{B}\)\emph{, as in Proposition 4, and let}
\({\widehat{M}}_{B}^{L,\text{pool}}\) \emph{be the lower bound of this
section computed from the collapsed design, with} \(\gamma_{RC}\)
\emph{in place of} \(\gamma_{22}\)\emph{, two inequalities for each
placebo of the collapsed design and} \(s\) \emph{the sign of}
\(\gamma_{RC}\)\emph{, under the conditions above. Then, whatever the
confidence level} \(1 - \xi\)\emph{,}
\(\Pr\{{\widehat{M}}_{B}^{L,\text{pool}} > M_{B}\} \rightarrow 1\)
\emph{as the sample grows.}

The collapsed design's multiplier already overstates the multiplier the
full design supports. Its point estimate inherits the overstatement, and
so does its lower bound. The bound is valid for the wrong target: it
lies below \(M_{B}^{\,\text{pool}}\) with probability at least
\(1 - \xi\), but as the sample grows it converges to
\(M_{B}^{\,\text{pool}}\) and therefore ends up above \(M_{B}\),
whatever confidence level is chosen. Pooling also pushes the collapsed
bound up toward \(M_{B}^{\,\text{pool}}\) faster: pooled cells are
larger, so standard errors are smaller, and a collapsed design has fewer
placebos and hence fewer inequalities to certify, so fewer chances for
one of them to stop the search early. The bound is meant to guard
against overstating robustness. Computed after a collapse, it overstates
robustness itself, and more data make the overstatement more certain
rather than less. The proof is in Appendix A.4.

\textbf{Computation.} Each condition is a scalar inequality in \(M_{0}\), so
\({\widehat{M}}_{B}^{L}\) is found by a one-dimensional search upward
from zero. The standard error of each linear combination comes from the
estimated variance matrix of the four interaction estimates, clustered
at the unit at which treatment varies: observations within that unit are
correlated over time, and treating them as independent draws would
overstate the information in the data and make the bound too high
(Bertrand et al., 2004).

\textbf{Normal and bootstrap bounds.} Each test compares a studentized
statistic, \(t_{k}(M_{0}) = \hat{c}_{k}/\widehat{\text{se}}(\hat{c}_{k})\)
with the cluster-robust standard error, against a critical value, and
the two bounds differ only in where the critical value comes from. The
\emph{normal bound} uses the normal critical value \(z_{1-\xi}\). The
\emph{bootstrap bound} uses a bootstrap-\(t\) critical value. Whole
clusters are resampled; on each resample the linear combination and its
cluster-robust standard error are recomputed, and the recentered
statistic \((\hat{c}^{*} - \hat{c})/\widehat{\text{se}}^{*}\) is formed;
the \(1 - \xi\) quantile of this statistic across resamples is the
critical value. The standard error is thus always computed within a
sample, the original or a resample; what the resamples supply is only
the critical value. This works because each statistic is a linear
combination of the estimates; the ratio \(\widehat{M}_{B}\), and a bound
computed from it, cannot be bootstrapped in this way. The recentered
statistic plays, on the resamples, the role that
\((\hat{c} - c)/\widehat{\text{se}}\) plays in the population: the
resample estimate \(\hat{c}^{*}\) takes the place of the estimate
\(\hat{c}\), and the original-sample estimate \(\hat{c}\) takes the
place of the true value \(c\). Its distribution approximates that of
\((\hat{c} - c)/\widehat{\text{se}}\) at any value of \(c\), the
boundary of the null, \(c = 0\), included, so the recentering already
builds the null into the procedure: the critical value is the quantile
of the distribution that the statistic \(\hat{c}/\widehat{\text{se}}\)
would have at that boundary, without the data being altered to satisfy
the null. Both rest on a large number of clusters and agree in the
limit. Neither is reliable when there are few clusters, and above all
when one group has few clusters. That group is usually the treated
group, but not always: each interaction is a linear combination of group
means, the variance of each group mean is estimated from that group's
clusters alone, and so the smallest group binds. The two bounds then
fail for different reasons. The normal bound rests on a normal
approximation to the studentized statistic that few clusters do not
justify; the cluster-robust variance tends to understate the sampling
variance, and in the saturated design without covariates a single
treated cluster contributes exactly nothing to it: the model fits that
cluster's cell means exactly, so its residuals sum to zero in each of
its cells. The bootstrap bound does not rely on that approximation, but
it can reproduce only the variation that the resamples contain: a
bootstrap stratified by group draws the single treated cluster in every
resample, so that cluster's variation never enters the critical value
(MacKinnon and Webb, 2017). Recomputing the cluster-robust standard
error on each resample does not help: the same cluster appears in every
resample with the same data, and in every resample it again contributes
nothing to the standard error. A gap between the two bounds is therefore
a warning, and the lower of the two is the one to read. Borrowing the
treated cluster's error from the untreated clusters, in the spirit of
Conley and Taber (2011), mitigates the bootstrap's problem without
removing it, since it assumes that the treated cluster's error is
distributed like the untreated clusters'. The same construction applied
to the short-regression coefficients \({\widehat{b}}_{gt}\) and their
variance matrix gives \({\widehat{M}}_{H}^{L}\).

\textbf{A Conley--Taber-type bound.} What the bound needs is the
distribution of the error \(\hat{c} - c\) of each linear combination
\(c = s\gamma_{22} \pm M_{0}\gamma_{P}\). That error has two sources. The
first is the noise in the untreated groups' means. The base control group's noise enters all four interactions, because every interaction is measured from the base cell; the placebo control group's noise enters only \(\gamma_{11}\) and \(\gamma_{12}\).
The second is the treated cluster's own noise; it enters only the two
interactions that involve the treated group, \(\gamma_{21}\) and
\(\gamma_{22}\). With a single treated cluster the data contain no
measure of the second source: the cluster-robust variance gives it zero
weight, and a bootstrap repeats the same cluster in every resample. The
bound therefore simulates both sources, one hypothetical sample at a
time. Take a design with a single treated cluster, and let untreated
group \(h\) contain \(G_{h}\) clusters. Each draw takes four steps,
once. First, the untreated clusters are resampled with replacement
within each group, the treated cluster is held fixed, and the
interactions are recomputed; their departure from the original estimates
reproduces the first source. Second, one untreated cluster \(j\) is
drawn at random from group \(h\), and its period means are taken as
deviations from its group's means,
\(d_{jt} = \bar{Y}_{jt} - \bar{Y}_{ht}\). Subtracting the group mean
removes everything systematic about the group, its trends and
interactions included, and leaves the cluster's own noise. The changes
from the base control period, \(d_{jt} - d_{j0}\) for \(t = 1, 2\), are
multiplied by \(\sqrt{G_{h}/(G_{h} - 1)}\). The factor plays the role of
a degrees-of-freedom correction: the group mean includes the drawn
cluster, which removes a share \(1/G_{h}\) of its variance, and the
factor restores it. Changes from the base period are used because that
is how the treated cluster's own noise enters the interactions, and both
changes come from the same cluster so that the two errors keep the
correlation they have through the shared base period. Third, these two
changes are added to the treated cluster's means in the far pre-period
and the post-treatment period. This moves \(\gamma_{21}\) and
\(\gamma_{22}\) by exactly those amounts and leaves \(\gamma_{11}\) and
\(\gamma_{12}\) unchanged; it reproduces the second source. Fourth, for
each linear combination the recomputed value minus the original estimate
is that draw's error: on the hypothetical samples the original estimate
plays the role of the true value. The bound uses the distribution of
these errors over \(B\) draws. At each \(M_{0}\) a test rejects when the
observed linear combination exceeds the \(1 - \xi\) quantile of its
errors (the 95th percentile at \(\xi = 0.05\)), and the bound is again
the first \(M_{0}\) at which some test fails to reject. As \(M_{0}\) rises, the
observed combination in the adverse direction falls and the spread of
its errors widens through the placebo term, so sooner or later a test
fails. The borrowed error is itself a difference-in-differences of one
untreated cluster against its own group, a placebo of one cluster.
Unlike the placebo interactions of the design, which measure systematic
differences between groups, these one-cluster placebos average to zero
within each group and carry only noise. The treated cluster's own error
is already in the estimate; what the data cannot supply, and the
borrowed errors do, is its distribution. With several treated clusters,
each borrows the error of its own randomly drawn untreated cluster, and
the borrowed errors are averaged over the treated group, because the
treated group's mean is the average of its clusters' means; in a
weighted design they are averaged with the same weights. The bound rests
on one assumption: the treated clusters' errors have the same
distribution as those of the untreated clusters (Conley and Taber, 2011;
Ferman and Pinto, 2019). The companion paper compares the normal,
bootstrap and Conley--Taber-type bounds in simulations as the number of
treated clusters varies (Ryu, 2026b).

\textbf{Projection, and why it is set aside.} Where a two-sided interval
is wanted, projection supplies one. Build a set \(\mathcal{R}\) of
candidate values for the vector
\(\left( \gamma_{11},\gamma_{12},\gamma_{21},\gamma_{22} \right)\) that
contains the true vector with probability at least \(1 - \xi\), such as
the Wald ellipsoid, whose radius is set by the \(1 - \xi\) quantile of a
chi-squared distribution with four degrees of freedom, and report the
smallest and largest values of the ratio over \(\mathcal{R}\). Whenever
\(\mathcal{R}\) contains the true vector, the true ratio lies between
these two values, so the interval inherits the coverage of
\(\mathcal{R}\) without any smoothness requirement (Scheffé, 1953;
Berger and Boos, 1994; Dufour and Taamouti, 2005; Chernozhukov et al.,
2013). We set it aside because it answers a two-sided, joint question
when the question that matters is one-sided. The region must cover all
four coefficients at once and on both sides, so its radius comes from a
chi-squared distribution with four degrees of freedom; each test of this
section concerns a single linear combination, one degree of freedom, and
spends its whole error probability on one side. At the same coverage the
projection threshold is therefore higher,
\(\sqrt{\chi_{4,0.95}^{2}} = 3.08\) against 1.645 at \(\xi = 0.05\), and
its lower end can never exceed the test-based bound: the same confidence
is bought with an unnecessary loss of precision. Its upper end,
moreover, is infinite whenever the region contains a point at which all
three placebo coefficients are zero, the usual situation when the
placebo estimates are small and imprecise.

\textbf{How this differs from the inference the literature reports.}
Honest DiD reports, at each candidate multiplier, a confidence set for
the treatment effect that is valid under the corresponding restriction,
and reads the breakdown value off the point at which that set first
contains zero; the sampling variability of the breakdown value itself is
not part of the output. The identified set for \(\theta\) at a given
\(M_{0}\) is fixed by Assumption MP; what the inference adds is a statement,
with stated confidence, about the multiples at which the sign of
\(\theta\) is identified: all those below \({\widehat{M}}_{B}^{L}\). In
this sense the lower bound makes honesty more honest: on top of the
partial identification that Honest DiD acknowledges, it acknowledges the
sampling uncertainty of the breakdown value itself.

\hypertarget{concluding-remarks}{%
\section{7. Concluding Remarks}\label{concluding-remarks}}

In its canonical form, difference-in-differences depends on an equality
between counterfactual paths that the data cannot confirm. Honest DiD
addressed that dependence by allowing the equality to fail by a bounded
amount and reporting how large the failure can be before a conclusion
changes. This paper develops Generalized Difference-in-Differences and
makes four contributions.

The first is that each multiplier can be stated in the other's language.
In the language of regularization, the breakdown value is the critical
handicap of a separable LASSO problem, whose solution is the
soft-thresholding rule. In the language of identification, where a
breakdown value takes the form of a ratio of long-regression
coefficients, the critical handicap takes that form too, as a ratio of
short-regression coefficients. Both multipliers are therefore critical
handicaps, and both are ratios of the treatment coefficient to the
largest placebo coefficient. What separates them is only whether the
correlations among the residualized interactions are dropped or kept,
and because those correlations never all vanish, the two multipliers are
in general different. What this adds is a new reading of robustness
itself. Guarding against a larger bias is the same as handicapping the
treatment signal more heavily, so the question that partial
identification asks, how large a failure of parallel trends a conclusion
can survive, is at the same time the question that regularization asks,
how heavy a handicap the treatment coefficient can carry and still be
the last to be shrunk to zero. The crossing pays twice. In concept, each
reading illuminates the other. In practice, the regularization path and
the asymmetric penalty that give the handicap its meaning never have to
be computed, because both questions come down to a comparison of
regression coefficients, the treatment coefficient against the largest
placebo coefficient. What remains is an ordinary estimation problem, and
the sampling uncertainty of the answer can be treated with the familiar
tools of regression analysis, as Section 6 does.

The second is the generalization this reinterpretation opens. The
placebo evidence need not come from the time axis alone: the group axis
supplies it too. A single restriction, Assumption MP, bounds the hidden
bias by \(M_{0}\) times the largest placebo the design displays, whether
that placebo lies along the time axis, along the group axis or at the
corner where the two meet. The same restriction and the same multiplier
therefore serve the 2-by-3 design of Honest DiD, the 3-by-2 design and
the 3-by-3 design alike, with no separate restriction for each direction
and no choice among placebos left to the researcher.

The third is that collapsing an available design makes a researcher
overconfident. When the base cell is kept, a collapse can only inflate
the multiplier and so overstate robustness, whatever the signs of the
placebos, as long as the groups or periods pooled together enter every
cell in the same proportions. When the base cell is absorbed, the
collapse tends to inflate it, most clearly when the untreated change
keeps the same direction along the group ordering, with no reversal at
the base control group. When the base cell is kept and the collapse
inflates the multiplier, even the lower confidence bound of the
collapsed design ends up above the full design's multiplier as the
sample grows. The extreme collapse, to the 2-by-2 design, removes every
placebo and leaves only the assumption of parallel trends; imposing that
assumption without honesty is therefore the most overconfident reading
of all. When the data support the full design, it should be reported.

The fourth is that, within that framework, the multipliers are
parameters to be estimated. The number to report is a one-sided lower
confidence bound, obtained by inverting one-sided tests of linear
inequalities. These tests avoid the kinks of the ratio, at which the
delta method and the ordinary bootstrap fail, and they remain well
defined even when every placebo estimate is close to zero, where the
estimated ratio itself is unstable.

One limitation is common to every design here. The scale presumes that
the hidden bias after treatment is of the kind the placebos display. A
shock that coincides with the treatment and acts only after it is not
measured by any placebo.

Three extensions remain. First, the framework should be integrated with
cohort-time estimators for staggered treatment, so that a design with
several adoption cohorts need not be reduced to a clean design with a
single cohort. Second, it should be extended to continuous treatment
intensities. The design here codes treatment as on or off, and every
interaction is a contrast of cell means. With a continuous intensity,
the treated cells would differ in dose, and the placebo evidence would
have to be measured against the same dose. Third, the GDD LASSO can also
be combined with synthetic controls. A synthetic control is a weighted
average of donor units, with the donor weights chosen to match the
treated group's path over a pre-treatment window. Fitting it over
different windows, over the whole pre-treatment period or over its
earlier or later parts, gives different synthetic units, and these can
play the roles of the design's comparison groups: one serves as the base
control group and the others as placebo control groups, each supplying
placebos along the group axis. Which of them comes nearest the treated
group's untreated path after treatment is not settled by the data and
can differ from one application to another; in keeping with the adverse
reading, each admissible synthetic unit would be tried in turn as the
base control group and the smallest lower bound reported. Because
synthetic units are fitted to the treated group's own path, the placebo
interactions they display can be small by construction, which would
inflate the multiplier spuriously; when that happens, and how the
estimation of the donor weights should enter the inference, is left for
future work.

\hypertarget{declaration-of-generative-ai-and-ai-assisted-technologies-in-the-writing-process}{%
\section{Declaration of Generative AI and AI-Assisted Technologies in
the Writing
Process}\label{declaration-of-generative-ai-and-ai-assisted-technologies-in-the-writing-process}}

During the preparation of this manuscript, the author used Claude (Anthropic), a generative AI tool, to support drafting, document organization, computational checking, and language editing. The author reviewed and edited the resulting material, verified the substantive arguments, computations and cited references, and takes full responsibility for the content of the manuscript.

\hypertarget{code-availability}{%
\section{Code Availability}\label{code-availability}}

The methods in this paper are implemented in the open-source package gdd for Python and R, available at \url{https://github.com/Keunkwan/GDD} (version 1.0.0). The script replication/check\_2026a.py in that repository reproduces the numerical examples in Appendix A.3.3.

\hypertarget{appendix-a.-technical-results-and-proofs}{%
\section{Appendix A. Technical Results and
Proofs}\label{appendix-a.-technical-results-and-proofs}}

This appendix proves the results that the main text does not prove. It
uses the population notation of the main text. Lemma A.1 and the proofs
of Proposition 3, Proposition 4(c) and Corollary 2 rest on cell counts
and are written for a sample, in the bold notation of Section 3.3; every
statement has its sample or population counterpart with sample averages
and expectations interchanged, \(n_{gt}/n\) and \(p_{gt}\) interchanged,
and \(\widehat{\gamma}\) and \(\gamma^{0}\) interchanged. Results that
rest on the cell structure take \(W\) to consist of the intercept and
the group and period dummies; Appendix A.5 treats covariates. The
interaction cells \(\mathcal{I}\) and the placebo cells \(\mathcal{P}\)
are those of Section 3.1. One condition is maintained throughout.

\emph{Assumption (A).} Every cell of the design has a positive share,
\(p_{gt} > 0\)(nine cells in the 3-by-3 design); in a sample, every cell
contains at least one observation, \(n_{gt} > 0\).

Under (A) each of the regressors in \(W\) and \(Z\) is a sum of cell
indicators, and each cell indicator is recovered from the regressors by
differencing, so the regressors are linearly independent and least
squares reproduces every cell mean.

\textbf{Corollary A.1 (full rank).} \emph{Under Assumption (A) the
residualized interactions} \({\widetilde{z}}_{gt}\) \emph{are linearly
independent, so} \(G\) \emph{is positive definite.}

\emph{Proof.} The vector
\(\left( W^{'},{\widetilde{z}}^{'} \right)^{'}\) is obtained from
\(\left( W^{'},Z^{'} \right)^{'}\) by subtracting from each interaction
a linear combination of \(W\), so its second-moment matrix is
nonsingular; because
\(E\left\lbrack W{\widetilde{z}}^{'} \right\rbrack = 0\), that matrix is
block diagonal, and its block \(G\) is nonsingular. \(\blacksquare\)

\hypertarget{a.1-fwl-reduction-the-lasso-path-and-cell-mean-contrasts}{%
\subsection{A.1 FWL reduction, the LASSO path, and cell-mean
contrasts}\label{a.1-fwl-reduction-the-lasso-path-and-cell-mean-contrasts}}

\textbf{FWL reduction.} For any fixed \(\gamma\), minimizing
\(E\left\lbrack \left( Y - W^{'}\beta - Z^{'}\gamma \right)^{2} \right\rbrack\)
over \(\beta\) leaves
\(E\left\lbrack \left( \widetilde{y} - {\widetilde{z}}^{'}\gamma \right)^{2} \right\rbrack\)
(Frisch--Waugh--Lovell). The penalty does not involve \(\beta\), so the
penalized problem with weights \(w_{gt}\) is equivalent to

\[\min_{\gamma}\ \frac{1}{2}E\left\lbrack \left( \widetilde{y} - {\widetilde{z}}^{'}\gamma \right)^{2} \right\rbrack + \alpha\sum_{gt\in \mathcal{I}}^{}w_{gt}\left| \gamma_{gt} \right|. \tag{A.1}\]

With the weights of (3.4), (A.1) is the GDD LASSO; with the Gram matrix
replaced by its diagonal, it is the separable problem (4.6).

Because \(G\) is positive definite (Corollary A.1), the objective of
(A.1) is strictly convex, so (A.1) has exactly one solution
\(\gamma(\alpha)\) for each \(\alpha \geq 0\). Comparing its objective
with that of \(\gamma = 0\) bounds the solution uniformly in \(\alpha\),
\(\parallel \gamma(\alpha) \parallel \leq 2\left( E\left\lbrack {\widetilde{y}}^{2} \right\rbrack/\lambda_{\min} \right)^{1/2}\)
with \(\lambda_{\min} > 0\) the smallest eigenvalue of \(G\), and
Berge's maximum theorem then makes the regularization path
\(\alpha \mapsto \gamma(\alpha)\) continuous (Berge, 1963; see also
Tibshirani, 2013, on uniqueness).

\textbf{Lemma A.1 (interaction estimates are cell-mean contrasts).}
\emph{Under Assumption (A), the least-squares estimate of each
interaction is}

\[{\widehat{\gamma}}_{gt} = \left( {\bar{Y}}_{gt} - {\bar{Y}}_{g0} \right) - \left( {\bar{Y}}_{0t} - {\bar{Y}}_{00} \right),\quad\quad gt\in \mathcal{I},\]

\emph{where} \({\bar{Y}}_{gt}\) \emph{is the sample mean of the outcome
in cell} \((g,t)\)\emph{. Given the cell counts,}
\(E\left\lbrack {\widehat{\gamma}}_{gt} \right\rbrack = \gamma_{gt}\)\emph{;
if in addition the observations are independent and those in the same
cell share a common variance} \(\sigma_{gt}^{2}\)\emph{, as under random
sampling within each cell, then}
\(\operatorname{Var}\left( {\widehat{\gamma}}_{gt} \right) = \sigma_{gt}^{2}/n_{gt} + \sigma_{g0}^{2}/n_{g0} + \sigma_{0t}^{2}/n_{0t} + \sigma_{00}^{2}/n_{00}\)\emph{.
Variances may differ across cells; if they also differ within a cell,
the formula holds with} \(\sigma_{gt}^{2}\) \emph{the average variance
in that cell.}

\hypertarget{a.2-the-penalized-loss-and-soft-thresholding}{%
\subsection{A.2 The penalized loss and soft
thresholding}\label{a.2-the-penalized-loss-and-soft-thresholding}}

\emph{The loss identity of Section 4.2.} Let \(\gamma^{0}\) be the
coefficient of the linear projection of \(\widetilde{y}\) on
\(\widetilde{z}\), so that
\(\widetilde{y} = {\widetilde{z}}^{'}\gamma^{0} + e\) with
\(E\left\lbrack \widetilde{z}e \right\rbrack = 0\). Then
\(E\left\lbrack \left( \widetilde{y} - {\widetilde{z}}^{'}\gamma \right)^{2} \right\rbrack = E\left\lbrack e^{2} \right\rbrack + \left( \gamma - \gamma^{0} \right)^{'}G\left( \gamma - \gamma^{0} \right)\);
halving and adding the penalty gives (4.3), and the same steps with
sample averages give its sample form.

\emph{Soft thresholding in the problem (4.6).} The objective of (4.6) is
a sum of one-coefficient terms
\(\frac{1}{2}\left( \gamma_{gt} - \gamma_{gt}^{0} \right)^{2} + \alpha\, w_{gt}\left| \gamma_{gt} \right|\),
each minimized by soft thresholding at \(\alpha w_{gt}\):

\[\gamma_{gt}(\alpha) = \operatorname{sgn}\left( \gamma_{gt}^{0} \right)\left( \left| \gamma_{gt}^{0} \right| - \alpha\, w_{gt} \right)_{+},\quad\quad\text{so}\quad\quad\tau_{gt} = \left| \gamma_{gt}^{0} \right|/w_{gt}, \tag{A.2}\]

which is (4.7).

\hypertarget{a.3-proofs-for-sections-4.4-and-4.5}{%
\subsection{A.3 Proofs for Sections 4.4 and
4.5}\label{a.3-proofs-for-sections-4.4-and-4.5}}

A.3.1 proves Proposition 3, A.3.2 proves Proposition 2 and Corollary 1,
and A.3.3 derives the one-placebo map of Section 4.5 and gives two
examples with three placebos.

\hypertarget{a.3.1-proof-of-proposition-3}{%
\subsubsection{A.3.1 Proof of Proposition
3}\label{a.3.1-proof-of-proposition-3}}

In a sample, Proposition 3 consists of three statements: (C1)
\({\widetilde{\mathbf{Z}}}^{'}\widetilde{\mathbf{Z}}\) is nonsingular;
(C2) it is not diagonal; and (C3) for interaction cells \(gt\) and
\(g't'\),

\[\left\lbrack \left( {\widetilde{\mathbf{Z}}}^{'}\widetilde{\mathbf{Z}} \right)^{- 1} \right\rbrack_{gt,\, g't'} = \frac{1}{n_{00}} + \frac{1\{ g = g'\}}{n_{g0}} + \frac{1\{ t = t'\}}{n_{0t}} + \frac{1\{(g,t) = (g',t')\}}{n_{gt}}, \tag{A.3}\]

so that every entry is at least \(1/n_{00} > 0\). With \(n_{gt}/n\)
replaced by \(p_{gt}\), (A.3) is the closed form for \(G^{- 1}\) in
Section 4.5.

\emph{Proof.} (C1) is Corollary A.1. For (C3), let the outcome errors be
independent across observations with unit variance; nothing in (A.3)
involves the outcome, so this is without loss of generality. By the FWL
theorem the variance matrix of the interaction estimates is then
\(\left( {\widetilde{\mathbf{Z}}}^{'}\widetilde{\mathbf{Z}} \right)^{- 1}\).
By Lemma A.1, \({\widehat{\gamma}}_{gt}\) is a double difference of four
cell means, each with variance \(1/n_{ab}\) for its cell \((a,b)\), and
two such contrasts covary only through the cells they share, each shared
cell contributing \(1/n_{ab}\) times the product of its two signs. Cell
\((0,0)\) enters every contrast with sign \(+\); cell \((g,0)\) enters
both contrasts, with sign \(-\) in each, when \(g = g'\); cell \((0,t)\)
likewise when \(t = t'\); and cell \((g,t)\) enters both only when
\((g,t) = (g',t')\). Every product of signs is \(+ 1\), which gives
(A.3). With at least two interaction cells, a matrix whose inverse has
no zero entry is not diagonal, which is (C2); with a single interaction
cell, as in the 2-by-2 design, the matrix is a scalar and the long and
short regressions coincide. The argument uses only that each interaction
is a double difference against one reference row and one reference
column, so it applies to any design and coding, with the count of the
reference cell in place of \(n_{00}\). \(\blacksquare\)

\hypertarget{a.3.2-proofs-of-proposition-2-and-corollary-1}{%
\subsubsection{A.3.2 Proofs of Proposition 2 and Corollary
1}\label{a.3.2-proofs-of-proposition-2-and-corollary-1}}

Both results follow from one lemma about the high-penalty end of the
regularization path, the penalty levels just below the smallest level at
which every coefficient is zero, where the first coefficient to leave
zero, the one with the largest weighted short-regression coefficient,
enters as \(\alpha\) is lowered. Write (A.1) with general weights
\(w_{gt} > 0\), so that the lemma covers the raw and the rescaled
weightings of Section 3.3, with or without the handicap.

\textbf{The optimality conditions.} Let
\(s_{gt}(\alpha) = E\left\lbrack {\widetilde{z}}_{gt}\left( \widetilde{y} - {\widetilde{z}}^{'}\gamma(\alpha) \right) \right\rbrack\)
be the covariance of interaction \(gt\) with the current residual. The
Karush--Kuhn--Tucker (KKT) conditions for (A.1) are

\[s_{gt}(\alpha) = \alpha w_{gt}\, \operatorname{sgn}\left( \gamma_{gt}(\alpha) \right)\ \text{ if }\gamma_{gt}(\alpha) \neq 0,\quad\quad\left| s_{gt}(\alpha) \right| \leq \alpha w_{gt}\ \text{ if }\gamma_{gt}(\alpha) = 0. \tag{A.4}\]

Because (A.1) is convex with a unique solution, \(\gamma(\alpha)\) is
the solution if and only if it satisfies (A.4). At \(\gamma = 0\) the
residual is \(\widetilde{y}\) itself and
\(s_{gt} = E\left\lbrack {\widetilde{z}}_{gt}\widetilde{y} \right\rbrack = c_{gt}b_{gt}\).
Let

\[\bar{\alpha} \equiv \max_{gt\in \mathcal{I}}\frac{c_{gt}\left| b_{gt} \right|}{w_{gt}}, \tag{A.5}\]

and let \(\mathcal{E}\) be the set of interaction cells attaining the
maximum. Assume \(\bar{\alpha} > 0\), which excludes the trivial case in
which the outcome is uncorrelated with every residualized interaction.

\textbf{Lemma A.2 (the high-penalty end of the path).} \emph{(i)}
\(\gamma(\alpha) = 0\) \emph{if and only if}
\(\alpha \geq \bar{\alpha}\)\emph{. (ii) There is}
\(\varepsilon \in \left( 0,\bar{\alpha} \right)\) \emph{such that, for
every}
\(\alpha \in \left( \bar{\alpha} - \varepsilon,\ \bar{\alpha} \right)\)\emph{,}
\(\gamma_{gt}(\alpha) = 0\) \emph{for all}
\(gt\notin \mathcal{E}\)\emph{, while} \(\gamma(\alpha) \neq 0\)\emph{.
(iii) Consequently} \(\tau_{gt} \leq \bar{\alpha} - \varepsilon\)
\emph{for every} \(gt\notin \mathcal{E}\)\emph{, and}
\(\tau_{gt} = \bar{\alpha}\) \emph{for at least one}
\(gt\in \mathcal{E}\)\emph{; in particular, if} \(\mathcal{E}\)
\emph{consists of a single cell} \(g^{*}t^{*}\)\emph{, then}
\(\tau_{g^{*}t^{*}} = \bar{\alpha}\)\emph{.}

\emph{Proof.} (i) At \(\gamma = 0\) only the second condition of (A.4)
applies, and it reads \(c_{gt}\left| b_{gt} \right| \leq \alpha w_{gt}\)
for every \(gt\), that is, \(\alpha \geq \bar{\alpha}\). Hence
\(\gamma(\alpha) = 0\) implies \(\alpha \geq \bar{\alpha}\); conversely,
for \(\alpha \geq \bar{\alpha}\) the zero vector satisfies (A.4) and is
therefore the solution. (ii) By continuity of the path,
\(\gamma(\alpha) \rightarrow \gamma\left( \bar{\alpha} \right) = 0\) as
\(\alpha\) rises to \(\bar{\alpha}\), so
\(s_{gt}(\alpha) \rightarrow c_{gt}b_{gt}\). For
\(gt\notin \mathcal{E}\) the limit has magnitude below
\(\bar{\alpha}w_{gt}\), so there is \(\varepsilon > 0\) with
\(\left| s_{gt}(\alpha) \right| < \alpha w_{gt}\) for all
\(gt\notin \mathcal{E}\) and all
\(\alpha \in \left( \bar{\alpha} - \varepsilon,\ \bar{\alpha} \right)\);
by (A.4) these coefficients are zero there, while by (i)
\(\gamma(\alpha) \neq 0\). (iii) For \(gt\notin \mathcal{E}\) the
coefficient is zero on
\(\left( \bar{\alpha} - \varepsilon,\ \bar{\alpha} \right)\) by (ii) and
on \(\lbrack\bar{\alpha},\infty)\) by (i), so
\(\tau_{gt} \leq \bar{\alpha} - \varepsilon\) by (4.4). By (i) every
\(\tau_{gt} \leq \bar{\alpha}\), and by (ii) some cell of the finite set
\(\mathcal{E}\) has a nonzero coefficient at values of \(\alpha\)
arbitrarily close to \(\bar{\alpha}\), so its hitting time is
\(\bar{\alpha}\). \(\blacksquare\)

\emph{Proof of Proposition 2.} With \(\nu = 1\) the weights are
\(w_{gt} = c_{gt}\), so the levels in (A.5) are
\(\left| b_{gt} \right|\). If the largest is attained only by
\(g^{*}t^{*}\), Lemma A.2(iii) gives (4.8). \(\blacksquare\)

\emph{Proof of Corollary 1.} With the weights of (3.4) the levels in
(A.5) are \(\left| b_{22} \right|/\nu\) for the treatment cell and
\(\left| b_{gt} \right|\) for the placebos. The treatment cell attains
\(\bar{\alpha}\) alone if and only if
\(\left| b_{22} \right|/\nu > \max_{gt\in \mathcal{P}}\left| b_{gt} \right|\),
that is, \(\nu < M_{H}\), and Lemma A.2(iii) then gives it the largest
hitting time; if \(\nu > M_{H}\), some placebo attains \(\bar{\alpha}\)
and the treatment cell does not, so by Lemma A.2(iii) it is outlived.
\(\blacksquare\)

\emph{A general weighting.} The proof of Lemma A.2 uses only convexity,
uniqueness and continuity, so it holds verbatim with any symmetric
positive-definite \(A\) in place of \(G\) in the form (4.3), the levels
becoming \(\left| \left( A\gamma^{0} \right)_{gt} \right|/w_{gt}\); this
is the form used in Section 4.3.

\hypertarget{a.3.3-the-one-placebo-map}{%
\subsubsection{A.3.3 The one-placebo
map}\label{a.3.3-the-one-placebo-map}}

Write \(\gamma_{T} \equiv \gamma_{22}\) and \(\gamma_{P}\) for the two
long-regression coefficients, \(c_{TT}\), \(c_{PP}\) and \(c_{PT}\) for
the entries of \(G\), \(u = c_{PT}/c_{TT}\), \(v = c_{PT}/c_{PP}\), and
\(\rho\) for the correlation of the two residualized interactions, so
that \(uv = \rho^{2}\). Dividing each row of the normal equations
\(G\gamma = E\left\lbrack \widetilde{z}\widetilde{y} \right\rbrack\) by
its diagonal entry gives \(b_{P} = \gamma_{P} + v\gamma_{T}\) and
\(b_{T} = \gamma_{T} + u\gamma_{P}\), so that, with
\(\gamma_{P} \neq 0\),

\[M_{H} = \frac{|k + u|}{|1 + vk|},\quad\quad k = \frac{\gamma_{T}}{\gamma_{P}},\quad\quad M_{B} = |k|. \tag{A.6}\]

The map \(k \mapsto (k + u)/(1 + vk)\) is linear-fractional, with
derivative \((1 - uv)/(1 + vk)^{2}\), and \(0 < uv = \rho^{2} < 1\) by
Corollary A.1 and Proposition 3. It is therefore strictly increasing on
each side of its pole \(k = - 1/v\), where \(b_{P} = 0\), and never the
identity. When \(c_{PP} = c_{TT}\), \(u = v = \rho\) and
\((k + \rho)^{2} - (1 + \rho k)^{2} = \left( k^{2} - 1 \right)\left( 1 - \rho^{2} \right)\),
so \(M_{B} > 1\) if and only if \(M_{H} > 1\). As
\(\rho^{2} \rightarrow 1\) the map tends to the constant \(1/v\), and as
\(\rho \rightarrow 0\) to the identity.

\emph{The correlation of the two columns.} With a single placebo, the
inverse of the \(2 \times 2\) Gram matrix with correlation \(\rho\) has
correlation \(- \rho\). By (A.3), its off-diagonal entry in the 2-by-3
design is \(1/n_{00} + 1/n_{20}\), from the two base-period cells both
contrasts share, and each diagonal entry adds \(1/n_{0t} + 1/n_{2t}\) to
it. The off-diagonal entry is positive, so \(\rho < 0\). Moreover,
\(- \rho\) tends to one when the shared cells are thin relative to the
others and to zero when they are heavy. The 3-by-2 design is the same
with groups and periods exchanged. In the balanced 2-by-3 design, the
fit of an interaction indicator on \(W\) is its row mean plus its column
mean minus its grand mean:
\(\frac{1}{3} + \frac{1}{2} - \frac{1}{6} = \frac{2}{3}\) in its own
cell and \(\frac{1}{3} - \frac{1}{6} = \frac{1}{6}\) in the other cells
of its group. The residual is therefore \(\frac{1}{3}\) and
\(- \frac{1}{6}\) there, and \(\rho = - \frac{1}{2}\).

\emph{Two sets of estimates with three placebos.} Take the balanced
3-by-3 design. The same fit,
\(\frac{1}{3} + \frac{1}{3} - \frac{1}{9}\), leaves
\({\widetilde{z}}_{gt}\) equal to \(\frac{4}{9}\) in its own cell,
\(- \frac{2}{9}\) in the four cells sharing only its group or only its
period, and \(\frac{1}{9}\) in the four sharing neither. All four
columns therefore have the same size, and two interactions have
correlation \(- \frac{1}{2}\) if they share a group or a period and
\(\frac{1}{4}\) otherwise. Dividing the normal equations by the common
size gives, with the coordinates ordered as
\(\left( \gamma_{11},\gamma_{12},\gamma_{21},\gamma_{22} \right)\),
\(\widehat{b} = \Omega\widehat{\gamma}\) with

\[\Omega = \begin{bmatrix}
1 & - \frac{1}{2} & - \frac{1}{2} & \frac{1}{4} \\
 - \frac{1}{2} & 1 & \frac{1}{4} & - \frac{1}{2} \\
 - \frac{1}{2} & \frac{1}{4} & 1 & - \frac{1}{2} \\
\frac{1}{4} & - \frac{1}{2} & - \frac{1}{2} & 1
\end{bmatrix}.\]

At \(\widehat{\gamma} = (0.3,\ 1,\ 1,\ 1.2)\) the treatment coefficient
is the largest, \({\widehat{M}}_{B} = 1.2\), but
\(\widehat{b} = ( - 0.4,\ 0.5,\ 0.5,\ 0.275)\) makes it the smallest,
\({\widehat{M}}_{H} = 0.55\): entered alone, the treatment interaction
gives up half of each neighboring placebo. At
\(\widehat{\gamma} = (0.4,\  - 1.1,\  - 1,\ 1)\) the reverse holds. Here
\({\widehat{M}}_{B} \approx 0.91\), but
\(\widehat{b} = (1.7,\  - 2.05,\  - 1.975,\ 2.15)\) gives
\({\widehat{M}}_{H} \approx 1.05\): with the neighboring placebos now
negative while the treatment interaction is positive, the same
correlation adds to the treatment interaction.

\hypertarget{a.4-proofs-of-propositions-4-and-5-and-corollary-2}{%
\subsection{A.4 Proofs of Propositions 4 and 5 and Corollary
2}\label{a.4-proofs-of-propositions-4-and-5-and-corollary-2}}

Cell means are written \(\mu_{gt}\), so that
\(\gamma_{gt} = \left( \mu_{gt} - \mu_{g0} \right) - \left( \mu_{0t} - \mu_{00} \right)\),
with \(\gamma_{gt} = 0\) whenever \(g = 0\) or \(t = 0\).

\emph{Proof of Proposition 4.} (a) Take the blocks and weights of
Section 5.3, the treated group, the post-treatment period, the base
control group and the base control period each being a block of its own
with weight one. Each cell of the collapsed design is a weighted average
of the cells it pools. Pooling a block \(B\) of groups and a block \(J\)
of periods gives
\(\mu_{BJ} = \sum_{g \in B}^{}{\sum_{t \in J}^{}v_{g}}u_{t}\mu_{gt}\);
the weights multiply in this simple way because each group in \(B\)
carries the same weight \(v_{g}\) in every period, and each period in
\(J\) the same weight \(u_{t}\) in every group. The base control group
and the base control period are blocks of their own, so the base cell
\((0,0)\) passes into the collapsed design with its mean \(\mu_{00}\)
unchanged, and the reference cells are averages along one axis only:
\(\mu_{B0} = \sum_{g \in B}^{}v_{g}\mu_{g0}\) in the base control period
and \(\mu_{0J} = \sum_{t \in J}^{}u_{t}\mu_{0t}\) in the base control
group. Because each set of weights sums to one,

\[\gamma_{BJ}^{\,\text{pool}} = \mu_{BJ} - \mu_{B0} - \mu_{0J} + \mu_{00} = \sum_{g \in B}^{}{\sum_{t \in J}^{}v_{g}}u_{t}\left( \mu_{gt} - \mu_{g0} - \mu_{0t} + \mu_{00} \right) = \sum_{g \in B}^{}{\sum_{t \in J}^{}v_{g}}u_{t}\,\gamma_{gt}.\]

The treated group and the post-treatment period are single blocks, so
\(\gamma_{RC}^{\,\text{pool}} = \gamma_{RC}\). Every other collapsed
interaction has \(B \neq \{ R\}\) or \(J \neq \{ C\}\), and neither
block contains the base control group or the base control period, so
every cell \((g,t)\) it averages has \(g,t \geq 1\) and
\((g,t) \neq (R,C)\): it averages placebos only.

(b) Each collapsed placebo is a weighted average of placebos of the full
design, with weights \(\lambda_{gt} = v_{g}u_{t} \geq 0\) that sum to
one. Its magnitude is therefore at most the average of their magnitudes,
which is at most the largest of them:

\[\left| \sum\lambda_{gt}\gamma_{gt} \right| \leq \sum\lambda_{gt}\left| \gamma_{gt} \right| \leq P.\]

Hence \(P^{\,\text{pool}} \leq P\), and since the numerator is
unchanged, \(M_{B}^{\,\text{pool}} \geq M_{B}\). Equality requires both
inequalities in the display to bind for some collapsed placebo, that is,
that placebo averages only placebos of magnitude \(P\) and a common
sign. For the absence of an upper bound, choose the placebos within a
pooled block so that their weighted average is \(\delta\) while their
magnitudes stay fixed, which two placebos of different signs allow, and
set every unpooled placebo to zero; then \(P\) is unchanged while
\(P^{\,\text{pool}} = |\delta|\), so
\(P/P^{\,\text{pool}} \rightarrow \infty\) as \(\delta \rightarrow 0\),
and at \(\delta = 0\) the collapsed multiplier is infinite.

(c) Without covariates each estimate is a contrast of sample cell means
(Lemma A.1), and the mean of a pooled cell is the count-weighted mean of
the cells it pools. Under the stated proportionality these count weights
have the product form \(v_{g}u_{t}\) of (a), so (a), and with it (b),
hold for the estimates. \(\blacksquare\)

\emph{Proof of Proposition 5.} (a) With the placebo control group's
share \(w\) the same in every period, the pooled control has cell mean
\({\overline{\mu}}_{t} = (1 - w)\mu_{0t} + w\mu_{1t}\), so
\({\overline{\mu}}_{t} - {\overline{\mu}}_{0} = (1 - w)\left( \mu_{0t} - \mu_{00} \right) + w\left( \mu_{1t} - \mu_{10} \right)\),
and

\[\gamma_{2t}^{\,\text{pool}} = \left( \mu_{2t} - \mu_{20} \right) - \left( {\overline{\mu}}_{t} - {\overline{\mu}}_{0} \right) = \gamma_{2t} - w\,\gamma_{1t}.\]

Pooling the two pre-treatment periods with weight \(v\) on the far
pre-period in every group is the same computation with groups and
periods exchanged and gives
\(\gamma_{g2}^{\,\text{pool}} = \gamma_{g2} - v\,\gamma_{g1}\). (b) If
\(\gamma_{11} = \gamma_{12} = 0\), (a) gives
\(\gamma_{2t}^{\,\text{pool}} = \gamma_{2t}\) for both \(t\), and the
full design's largest placebo is \(\left| \gamma_{21} \right|\), so
\(M_{B}^{\,\text{pool}} = M_{B}\); the period collapse is the same with
\(\gamma_{11}\) and \(\gamma_{21}\) removed. (c) If \(\gamma_{22}\)
shares the sign of \(- \gamma_{21}\), that is,
\(\gamma_{21}\gamma_{22} < 0\), then \(\gamma_{22}\) and
\(- v\gamma_{21}\) have the same sign, so
\(\left| \gamma_{22} - v\gamma_{21} \right| = \left| \gamma_{22} \right| + v\left| \gamma_{21} \right|\);
the group collapse is identical. \(\blacksquare\)

\emph{Proof of Corollary 2.} Fix \(K\) with
\(M_{B} < K < M_{B}^{\,\text{pool}}\). On \(\lbrack 0,K\rbrack\) every
collapsed combination \(s\gamma_{RC} \pm M_{0}\gamma_{P}^{\,\text{pool}}\)
is at least \(\left| \gamma_{RC} \right| - KP^{\,\text{pool}} > 0\),
while its estimate and standard error converge at rate \(n^{- 1/2}\)
uniformly in \(M_{0}\) under the conditions of Section 6.2. Every
\(t\)-statistic therefore diverges, all tests reject at every
\(M_{0} \leq K\) with probability tending to one, and
\({\widehat{M}}_{B}^{L,\text{pool}} \geq K > M_{B}\). Since the bound
never exceeds the point estimate, it converges to
\(M_{B}^{\,\text{pool}}\) when that is finite. \(\blacksquare\)

\hypertarget{a.5-covariates}{%
\subsection{A.5 Covariates}\label{a.5-covariates}}

The results that use only the residualized outcome and interactions (the
FWL reduction and the loss identity, Propositions 1 and 2, Corollary 1,
Lemma A.2, the omitted-variable identity, (A.6), and the inference of
Section 6) hold verbatim when \(W\) also contains ordinary covariates
\(X\), since they use only \(\gamma\) and \(G\). With covariates the
interaction coefficients are covariate-adjusted contrasts,

\[\gamma_{gt}^{\,\text{adj}} = \gamma_{gt} - \left\lbrack \left( E\lbrack X \mid g,t\rbrack - E\lbrack X \mid g,0\rbrack \right) - \left( E\lbrack X \mid 0,t\rbrack - E\lbrack X \mid 0,0\rbrack \right) \right\rbrack^{'}\eta,\]

where \(\gamma_{gt}\) is the unadjusted contrast (3.1) and \(\eta\) is the common slope identified from within-cell
variation. Adding \(X\) to the regression is the same as adjusting the outcome by \(X'\eta\):
\(\gamma_{gt}^{\,\text{adj}}\) is the difference-in-differences of the cell means of
\(Y - X'\eta\), that is, the unadjusted contrast minus the difference-in-differences of the
covariate cell means times \(\eta\). The slope \(\eta\) is obtained by demeaning the outcome and
\(X\) within each of the nine cells, pooling, and regressing one on the other; by the FWL theorem
this is the coefficient on \(X\) in the regression that contains the nine cell indicators and
\(X\). It assumes a common slope in every cell, the treated post-treatment cell included, and is
identified as long as \(X\) varies within at least one cell. Every statement of the paper then applies to \(\gamma_{gt}^{\,\text{adj}}\) in
place of \(\gamma_{gt}\), and the standard errors and bounds come from the single regression with
\(X\), not from a two-step plug-in. Two qualifications follow. First, the
identification argument of Section 4.1 now concerns the outcome net of
the linear adjustment \(X^{'}\eta\), so it is for that adjusted outcome
that parallel trends, or its bounded failure, must hold. When the
covariates' own cell means have a nonzero difference-in-differences,
adjusting for them shifts every interaction by that amount, the
bracketed term above. If the covariates are valid controls ---
determined before treatment, unaffected by it, with a common slope
identified from within-cell variation --- the adjusted interactions are
the ones to interpret. Because the treated post-treatment cell also enters the
estimation of \(\eta\), in every cell \(X\) must be determined before treatment and must not
respond to its anticipation. Second, the interaction variables stay linearly
independent (Corollary A.1) unless some combination of the covariates is
constant within cells.

If the effect may vary with \(X\) inside the treated cell, that cell can be given its own
centred slope by adding \(D_{22}\,(X - \bar{X}_{22})'\delta\) to the regression, where \(D_{22}\)
indicates the treated post-treatment cell and \(\bar{X}_{22}\) its mean of \(X\) inside the treated cell. This lets the slope on \(X\) differ in the treated cell. The common slope
\(\eta\) then comes from the eight untreated cells alone, \(\gamma_{22}\) is read at the treated
cell's mean of \(X\), the standard errors and bounds still come from one regression, and
\(\delta = 0\) tests whether the slope differs there. Dropping the treated cell instead, as imputation estimators do, gives the same \(\eta\) but takes \(\gamma_{22}\) out of the regression; it would then have to be recovered in a second step, with its covariance with the placebos rebuilt there.

\hypertarget{references}{%
\section{References}\label{references}}

Abadie, Alberto. 2005. ``Semiparametric Difference-in-Differences
Estimators.'' \emph{Review of Economic Studies} 72(1): 1--19.
\url{https://doi.org/10.1111/0034-6527.00321}.

Abadie, Alberto, Alexis Diamond, and Jens Hainmueller. 2010. ``Synthetic
Control Methods for Comparative Case Studies: Estimating the Effect of
California's Tobacco Control Program.'' \emph{Journal of the American
Statistical Association} 105(490): 493--505.
\url{https://doi.org/10.1198/jasa.2009.ap08746}.

Arkhangelsky, Dmitry, Susan Athey, David A. Hirshberg, Guido W. Imbens,
and Stefan Wager. 2021. ``Synthetic Difference-in-Differences.''
\emph{American Economic Review} 111(12): 4088--4118.
\url{https://doi.org/10.1257/aer.20190159}.

Ashenfelter, Orley, and David Card. 1985. ``Using the Longitudinal
Structure of Earnings to Estimate the Effect of Training Programs.''
\emph{Review of Economics and Statistics} 67(4): 648--660.
\url{https://doi.org/10.2307/1924810}.

Berge, Claude. 1963. \emph{Topological Spaces}. Translated by E. M.
Patterson. Edinburgh: Oliver and Boyd.

Berger, Roger L. 1982. ``Multiparameter Hypothesis Testing and
Acceptance Sampling.'' \emph{Technometrics} 24(4): 295--300.

Berger, Roger L., and Dennis D. Boos. 1994. ``P Values Maximized over a
Confidence Set for the Nuisance Parameter.'' \emph{Journal of the
American Statistical Association} 89(427): 1012--1016.
\url{https://doi.org/10.1080/01621459.1994.10476836}.

Berger, Roger L., and Jason C. Hsu. 1996. ``Bioequivalence Trials,
Intersection-Union Tests and Equivalence Confidence Sets.''
\emph{Statistical Science} 11(4): 283--319.

Bertrand, Marianne, Esther Duflo, and Sendhil Mullainathan. 2004. ``How
Much Should We Trust Differences-in-Differences Estimates?''
\emph{Quarterly Journal of Economics} 119(1): 249--275.
\url{https://doi.org/10.1162/003355304772839588}.

Brodeur, Abel, Nikolai Cook, and Anthony Heyes. 2020. ``Methods Matter:
p-Hacking and Publication Bias in Causal Analysis in Economics.''
\emph{American Economic Review} 110(11): 3634--3660.
\url{https://doi.org/10.1257/aer.20190687}.

Box, George E. P., and David R. Cox. 1964. ``An Analysis of
Transformations.'' \emph{Journal of the Royal Statistical Society,
Series B} 26(2): 211--252.
\url{https://doi.org/10.1111/j.2517-6161.1964.tb00553.x}.

Callaway, Brantly, and Pedro H. C. Sant'Anna. 2021.
``Difference-in-Differences with Multiple Time Periods.'' \emph{Journal
of Econometrics} 225(2): 200--230.
\url{https://doi.org/10.1016/j.jeconom.2020.12.001}.

Card, David, and Alan B. Krueger. 1994. ``Minimum Wages and Employment:
A Case Study of the Fast-Food Industry in New Jersey and Pennsylvania.''
\emph{American Economic Review} 84(4): 772--793.

Chernozhukov, Victor, Sokbae Lee, and Adam M. Rosen. 2013.
``Intersection Bounds: Estimation and Inference.'' \emph{Econometrica}
81(2): 667--737. \url{https://doi.org/10.3982/ECTA8718}.

Conley, Timothy G., and Christopher R. Taber. 2011. ``Inference with
`Difference in Differences' with a Small Number of Policy Changes.''
\emph{Review of Economics and Statistics} 93(1): 113--125.
\url{https://doi.org/10.1162/REST_a_00049}.

Currie, Janet, Henrik Kleven, and Esmée Zwiers. 2020. ``Technology and
Big Data Are Changing Economics: Mining Text to Track Methods.''
\emph{AEA Papers and Proceedings} 110: 42--48.
\url{https://doi.org/10.1257/pandp.20201058}.

de Chaisemartin, Clément, and Xavier D'Haultfœuille. 2020. ``Two-Way
Fixed Effects Estimators with Heterogeneous Treatment Effects.''
\emph{American Economic Review} 110(9): 2964--2996.
\url{https://doi.org/10.1257/aer.20181169}.

Donoho, David L., and Iain M. Johnstone. 1994. ``Ideal Spatial
Adaptation by Wavelet Shrinkage.'' \emph{Biometrika} 81(3): 425--455.
\url{https://doi.org/10.1093/biomet/81.3.425}.

Dufour, Jean-Marie, and Mohamed Taamouti. 2005. ``Projection-Based
Statistical Inference in Linear Structural Models with Possibly Weak
Instruments.'' \emph{Econometrica} 73(4): 1351--1365.

Efron, Bradley, Trevor Hastie, Iain Johnstone, and Robert Tibshirani.
2004. ``Least Angle Regression.'' \emph{Annals of Statistics} 32(2):
407--499.

Fang, Zheng, and Andres Santos. 2019. ``Inference on Directionally
Differentiable Functions.'' \emph{Review of Economic Studies} 86(1):
377--412. \url{https://doi.org/10.1093/restud/rdy049}.

Ferman, Bruno, and Cristine Pinto. 2019. ``Inference in
Differences-in-Differences with Few Treated Groups and
Heteroskedasticity.'' \emph{Review of Economics and Statistics} 101(3):
452--467. \url{https://doi.org/10.1162/rest_a_00759}.

Goldsmith-Pinkham, Paul. 2026. ``Tracking the Credibility Revolution
across Fields.'' NBER Working Paper 35051. Earlier version:
arXiv:2405.20604, 2024.

Goodman-Bacon, Andrew. 2021. ``Difference-in-Differences with Variation
in Treatment Timing.'' \emph{Journal of Econometrics} 225(2): 254--277.
\url{https://doi.org/10.1016/j.jeconom.2021.03.014}.

MacKinnon, James G., and Matthew D. Webb. 2017. ``Wild Bootstrap
Inference for Wildly Different Cluster Sizes.'' \emph{Journal of Applied
Econometrics} 32(2): 233--254. \url{https://doi.org/10.1002/jae.2508}.

Manski, Charles F. 2003. \emph{Partial Identification of Probability
Distributions}. New York: Springer.

Manski, Charles F., and John V. Pepper. 2018. ``How Do Right-to-Carry
Laws Affect Crime Rates? Coping with Ambiguity Using Bounded-Variation
Assumptions.'' \emph{Review of Economics and Statistics} 100(2):
232--244. \url{https://doi.org/10.1162/REST_a_00689}.

Parsons, Christopher A., Johan Sulaeman, Michael C. Yates, and Daniel S.
Hamermesh. 2011. ``Strike Three: Discrimination, Incentives, and
Evaluation.'' \emph{American Economic Review} 101(4): 1410--1435.

Price, Joseph, and Justin Wolfers. 2010. ``Racial Discrimination among
NBA Referees.'' \emph{Quarterly Journal of Economics} 125(4):
1859--1887.

Rambachan, Ashesh, and Jonathan Roth. 2023. ``A More Credible Approach
to Parallel Trends.'' \emph{Review of Economic Studies} 90(5):
2555--2591. \url{https://doi.org/10.1093/restud/rdad018}.

Roth, Jonathan. 2022. ``Pretest with Caution: Event-Study Estimates
after Testing for Parallel Trends.'' \emph{American Economic Review:
Insights} 4(3): 305--322. \url{https://doi.org/10.1257/aeri.20210236}.

Roth, Jonathan, and Pedro H. C. Sant'Anna. 2023. ``When Is Parallel
Trends Sensitive to Functional Form?'' \emph{Econometrica} 91(2):
737--747. \url{https://doi.org/10.3982/ECTA19402}.

Roth, Jonathan, Pedro H. C. Sant'Anna, Alyssa Bilinski, and John Poe.
2023. ``What's Trending in Difference-in-Differences? A Synthesis of the
Recent Econometrics Literature.'' \emph{Journal of Econometrics} 235(2):
2218--2244. \url{https://doi.org/10.1016/j.jeconom.2023.03.008}.

Ryu, Keunkwan. 2026b. ``Generalized Difference-in-Differences in Practice: A Robustness Audit of Published Studies.'' Working paper, Seoul National University.

Sant'Anna, Pedro H. C., and Jun Zhao. 2020. ``Doubly Robust
Difference-in-Differences Estimators.'' \emph{Journal of Econometrics}
219(1): 101--122. \url{https://doi.org/10.1016/j.jeconom.2020.06.003}.

Scheffé, Henry. 1953. ``A Method for Judging All Contrasts in the
Analysis of Variance.'' \emph{Biometrika} 40(1--2): 87--104.
\url{https://doi.org/10.1093/biomet/40.1-2.87}.

Sun, Liyang, and Sarah Abraham. 2021. ``Estimating Dynamic Treatment
Effects in Event Studies with Heterogeneous Treatment Effects.''
\emph{Journal of Econometrics} 225(2): 175--199.
\url{https://doi.org/10.1016/j.jeconom.2020.09.006}.

Tibshirani, Robert. 1996. ``Regression Shrinkage and Selection via the
Lasso.'' \emph{Journal of the Royal Statistical Society, Series B}
58(1): 267--288.
\url{https://doi.org/10.1111/j.2517-6161.1996.tb02080.x}.

Tibshirani, Ryan J. 2013. ``The Lasso Problem and Uniqueness.''
\emph{Electronic Journal of Statistics} 7: 1456--1490.
\url{https://doi.org/10.1214/13-EJS815}.

Wolak, Frank A. 1989. ``Testing Inequality Constraints in Linear
Econometric Models.'' \emph{Journal of Econometrics} 41(2): 205--235.
\url{https://doi.org/10.1016/0304-4076(89)90094-8}.

Zou, Hui. 2006. ``The Adaptive Lasso and Its Oracle Properties.''
\emph{Journal of the American Statistical Association} 101(476):
1418--1429. \url{https://doi.org/10.1198/016214506000000735}.

\end{document}